\documentclass[11pt,a4paper]{article}
\usepackage{fullpage}
\usepackage[utf8]{inputenc}
\usepackage{amsthm,amssymb}
\usepackage[leqno]{amsmath}
\usepackage{mathtools}
\usepackage[sort]{cite}
\usepackage{titling,authblk}
\usepackage{hyperref}
\usepackage{caption}
\usepackage{subcaption}
\usepackage{graphicx}
\usepackage{setspace}
\usepackage{xcolor}
\hypersetup{
colorlinks=true,       
linkcolor=blue,        
citecolor=red,         
filecolor=magenta,     
urlcolor=blue,         
linktocpage=true,
pdftitle={Envy-Free Pricing under Monotone Decay Valuations},
pdfauthor={Freija van Lent, Julian Golak, Alexander Grigoriev}
}

\usepackage{pgfplots}
\pgfplotsset{compat=1.18}
\usepgfplotslibrary{fillbetween}
\usepackage{tikz}

\usepackage{enumitem}

\DeclareMathOperator*{\argmax}{arg\,max}

\allowdisplaybreaks[4] 

\theoremstyle{plain}
\newtheorem{thm}{Theorem}
\newtheorem{lemma}[thm]{Lemma}

\theoremstyle{definition}

\title{Envy-Free Pricing under Monotone Decay Valuations}
\date{}

\author[a,*]{Freija van Lent}
\author[b]{Julian Golak}
\author[a]{Alexander Grigoriev}

\affil[a]{\footnotesize Department of Data Analytics and Digitalisation, Maastricht University, PO Box 616, 6200 MD Maastricht, The Netherlands.}
\affil[b]{\footnotesize Institute of Operations Management, University of Hamburg Business School, Moorweidenstraße 18, 20148 Hamburg, Germany.}
\affil[*]{\footnotesize Corresponding author. Email: f.vanlent@maastrichtuniversity.nl}

\begin{document}
\maketitle

\begin{abstract}
We study envy-free pricing with unit demand under a structured class of valuations in which each customer’s value decreases monotonically with a one-dimensional parameter, such as distance or time. This monotone decay induces a natural geometric representation and yields strong structural properties of optimal solutions.
We consider a model in which all customers share a preferred location and each customer's valuation decreases linearly with the Euclidean distance from it, where customers who value this location more are also more sensitive to distance. The operator assigns prices to locations and seeks an envy-free allocation that maximizes revenue under distance-uniform pricing. This setting can be interpreted geometrically, but also captures temporal decay models common in revenue management, where willingness to pay decreases over time.
For the continuous uncapacitated variant, we show that optimal pricing curves are upper envelopes of the winners' envy-freeness thresholds and we obtain a fully polynomial-time approximation scheme based on dynamic programming. For the discrete variant, where locations have capacities induced by regular layouts, we obtain an exact pseudo-polynomial-time dynamic program. Finally, we establish a connection between the discrete model and lattice-based counting, linking feasible allocations to geometric properties of underlying seat arrangements.
Our results highlight a structured subclass of envy-free pricing induced by one-dimensional monotone decay, in which strong geometric properties can be exploited algorithmically. While the precise complexity of this class remains open, our findings demonstrate that it admits efficient approximation and structured solution methods, unifying geometric and temporal interpretations within a common framework.
\end{abstract}

\noindent{\sloppy\textbf{Keywords:} Envy-free pricing; Revenue maximization; Unit-demand valuations; Fully polynomial-time approximation scheme; Dynamic programming; Seat pricing; Spatial pricing\par}

\section{Introduction and problem definition}
\label{sec:intro}

Envy-free pricing under unit-demand valuations is a central problem in combinatorial optimization and algorithmic pricing, and is known to be computationally hard in general. At the same time, many tractable cases arise from additional structure in the underlying valuations.

In this paper, we study envy-free pricing under a geometrically structured class of valuations. All customers share a preferred location in the plane, and each customer's valuation decreases linearly with the Euclidean distance from this location.
This valuation model is an instance of a one-dimensional monotone decay structure: each customer’s value depends on a single scalar parameter and decreases monotonically along this dimension. This property is the key source of the structure we exploit in our model.
The valuation structure induces a natural geometric embedding of the problem and introduces a radial symmetry in the valuation space. Rather than viewing this as a literal application, we treat this model as a canonical setting in which geometric structure can be exploited algorithmically.

While the model admits a natural geometric interpretation, its structure is not inherently spatial. The radial dimension can equivalently be interpreted as time elapsed from a reference point, with valuations decreasing accordingly. Such time-decay models are standard in revenue management and logistics, where willingness to pay diminishes over time. From this perspective, the central symmetry of the model emerges from a single time-zero assumption, and our framework can be viewed as capturing a broader class of pricing problems with monotone temporal decay. This dual interpretation highlights that the algorithmic structure we exploit stems from the underlying one-dimensional structure rather than geometry per se.

We show that this viewpoint yields strong structural consequences. In particular, optimal envy-free prices admit a piecewise-linear representation whose segments align with customer valuation lines, and whose breakpoints can be characterized via geometric arrangements. This structure enables dynamic programming algorithms for both continuous and discrete variants of the problem. Beyond algorithmic implications, our results reveal a connection between envy-free pricing, geometric line arrangements, and lattice-based counting that arises from regular seating layouts.

We now formalize the geometric pricing model underlying these structural insights. Consider a planetarium selling a set of seats $\mathcal{S}$ to a group of customers $\mathcal{N}$ with $n = |\mathcal{N}|$. We assume that the seats are identical rectangles with parallel sides. Every seat \(s\) is characterized by the coordinate \(\lambda(s)\in \mathbb{R}^2\) of its center point. The seat centers form a lattice with horizontal spacing $w > 0$ and vertical spacing $h > 0$. They are the tile centers of a periodic (rectangular or staggered) tessellation of the plane, or the points of a single row. Every seat is inscribed in its tile with the seat center at the center of the tile, so no two seats intersect in their interiors, and the seat width and depth are at most $w$ and $h$. Note that every such layout is centrally symmetric. We place the origin of the plane at the center of one tile and its seat. The described setting resembles the layout of any concentric exhibition and explains the choice of planetarium as an application. Due to the circular shape of a planetarium, it is natural to assume that each customer desires to sit at the central seat (origin), further referred to as $s_0$, for the best view. Let the venue's layout be denoted by $\Lambda \coloneqq \{\lambda(s) \mid s\in \mathcal{S}\}$. Note that we deliberately do not specify that $\mathcal{S}$ should be finite or even countable, as we also deal with the extreme case $\mathcal{S}=\mathbb{R}^2$ where every point in the plane is a seat.

In this paper, we consider a special case of unit demand, i.e., every customer is willing to occupy either a single seat or no seat at all dependent on seat pricing. Customers are characterized by their valuations and we let $\bar{v}_i > 0$ denote the maximum willingness of customer $i \in \mathcal{N}$ to pay for the central seat $s_0$. For every customer, her valuation for any other seat $s$ linearly decreases with the distance between $s$ and the central seat $s_0$. Formally, for every customer  $i \in \mathcal{N}$ and every seat $s\in \mathcal{S}$,
the valuation function is defined as $v_i(s) \coloneqq \bar{v}_i - \alpha_i \|\lambda(s)-\lambda(s_0)\|_2$, where $\|\cdot\|_2$ is the Euclidean norm and \(\alpha_i > 0\) is the customer-specific price deterioration rate per distance unit.
We assume that for any two customers $i, j \in \mathcal{N}$, if $\bar{v}_i > \bar{v}_j$ then $\alpha_i > \alpha_j$. This implies that customers who highly value the central seat are more sensitive to deviate from the origin.

Furthermore, it is assumed that the operator has knowledge of the customers' valuations, i.e., $\bar{v}_i$ and $\alpha_i$ for all  $i \in \mathcal{N}$. This is a widely used assumption in algorithmic pricing, explained by the ability to retrieve customers' utilities and valuations from historic observation and marketing research. We use symbol $\emptyset$ to indicate that a customer is not getting any seat in $\mathcal{S}$. In such a case, we assume that the valuation for not being seated is zero, i.e., $v_i(\emptyset) = 0$ for all customers $i\in \mathcal{N}$. Finally, we assume that
the customers are indexed in decreasing order of their valuation for the central seat, that is, \(\bar{v}_1 > \bar{v}_2 > \ldots >  \bar{v}_n\), and hence \(\alpha_1 > \alpha_2 > \ldots > \alpha_n\). Thus, the planetarium and customers define a \emph{market} that we denote by the tuple $\Gamma= (\mathcal{N}, \mathcal{S}, \Lambda, (v_i)_{i\in \mathcal{N}})$.

The planetarium operator determines a \emph{price function} $p\colon \mathcal{S}\cup \{\emptyset\}\to \mathbb{R}$ with $p(s) \geq 0$ for all $s \in \mathcal{S}$ and $p(\emptyset)=0$ and an allocation $X = \{x_1, \ldots, x_n\}$ of customers to seats, where $x_i\in \mathcal{S}\cup\{\emptyset\}$, $i \in \mathcal{N}$, such that no two customers are allocated to one seat in $\mathcal{S}$. We refer to customers who receive a seat from $\mathcal{S}$ as \emph{winners} and we denote the set of winners by $\mathcal{W}=\{i\in\mathcal{N} \mid x_i \in \mathcal{S}\}$. Given a price function $p$, the utility of a customer $i\in \mathcal{N}$ at seat $s\in \mathcal{S}\cup\{\emptyset\}$ is defined as $u_i(s) \coloneqq v_i(s) - p(s)$, where $v_i(s)$ is the customer's valuation and $p(s)$ is the price for seat $s$.  An allocation $X$ is called \emph{envy-free} if every customer is assigned to a seat that maximizes her utility, i.e., for every customer $i\in \mathcal{N}$, it holds that $x_i\in\argmax\{u_i(s)\mid s\in\mathcal{S}\cup\{\emptyset\}\}$. As  $p(\emptyset)=0$ and $v_i(\emptyset)=0$ for every customer $i\in \mathcal{N}$, in any envy-free allocation all customers have nonnegative utilities and utilities of all non-winners equal zero. We refer to a pair of pricing and allocation $(p,X)$ as an \emph{envy-free solution} if, given prices~$p$, the allocation $X$ is envy-free. For a market $\Gamma$ and a solution $(p,X)$, the \emph{revenue} of the planetarium is the sum of the prices of allocated seats, that is, $\mathrm{rev}(p,X) = \sum_{i\in \mathcal{W}} p(x_i)$.
The aim of the planetarium operator is to find an envy-free solution such that the revenue is maximized. We refer to a solution that maximizes the revenue as \emph{optimal} and refer to this problem as the \emph{concentric envy-free pricing problem}.
To avoid ambiguity in the definition of the revenue, we break ties between buying and not buying in favor of buying. Every customer whose maximum utility is nonnegative is a winner, i.e.,
\[
  \max_{s\in\mathcal{S}}\{v_i(s)-p(s)\} < 0 \qquad \text{for all } i\in\mathcal{N}\setminus\mathcal{W}.
\]
We refer to this as \emph{strict participation}. It prevents the operator from turning away a customer who is willing to pay a posted price. In the uncapacitated continuous problem, strict participation does not change the optimal revenue. A non-winner with zero maximum utility can be allocated to a point that maximizes her utility without affecting any other customer, and this does not decrease the revenue. With capacities, this is no longer possible. The ranges at which such a customer has zero utility may be fully occupied, and strict participation can lower the optimal revenue.

We distinguish between two different versions of the problem. In the \emph{continuous concentric envy-free pricing problem}, we consider a continuum of seats that spans the entire Euclidean plane and any number of customers may be allocated to the same distance, including the origin. This means that the problem is uncapacitated. In contrast, the \emph{discrete concentric envy-free pricing problem} features a countable set of seats within the Euclidean plane while respecting seat size constraints. This approach aligns seat size and arrangement with practical seating configurations.

\paragraph{Previous work.}

Envy-free pricing can be understood as an adaptation of stability and equilibrium concepts in combinatorial markets. Beyond serving as an intuitive framework to ensure market fairness, it decentralizes the market dynamics, allowing buyers to autonomously converge to their optimal choices. Thus, with only minimal coordination for tie-breaking, prices are sufficient incentives to guide the market towards a desired allocation~\cite{cohen2016invisible}. The concept of envy-freeness is closely related to the Walrasian equilibrium, which is one of the fundamental economic principles in markets. This equilibrium represents envy-free pricing while also ensuring market clearance. In the case at hand, a Walrasian equilibrium would be an envy-free solution with all unsold seats priced at zero. It was shown that such a pricing and allocation strategy maximizes social welfare, which is the combined value of items allocated to their respective customers; see, e.g., Paes Leme and Wong~\cite{paes2020computing}. However, ensuring that every item is sold might result in lower revenues, which contradicts the objectives of a market maker aiming to maximize her profit. As a result, Guruswami et al.~\cite{guruswami2005profit} initiated the study of revenue maximization under envy-free pricing. They utilized the fairness condition from the Walrasian equilibrium while dropping the market clearing condition to shift focus on maximizing revenue rather than social welfare. Guruswami et al. show that finding a revenue-maximizing envy-free solution is APX-hard even under unit demand, but the problem admits a polynomial-time $O(\log n)$-approximation algorithm, where $n$ is the number of customers. Subsequently, Briest~\cite{briest2008uniform} showed that, under certain complexity assumptions, the unit-demand envy-free pricing problem admits no $O(\log^{\varepsilon} n)$-approximation for some $\varepsilon > 0$, and related variants were shown to be hard to approximate within $O(\log^{\varepsilon} n)$ and even within polynomial factors by Briest and Krysta~\cite{briest2011buying} and Chalermsook, Laekhanukit, and Nanongkai~\cite{chalermsook2013independent}. These findings suggest that the logarithmic approximation ratio of Guruswami et al. cannot be substantially improved.

In response to the inherent complexity of envy-free pricing problems under general valuations, a distinct line of research has emerged that focuses on analyzing envy-free pricing problems under specific structures of valuations. Chen, Ghosh, and Vassilvitskii~\cite{chen2008optimal} studied a problem where valuations are based on a common underlying shortest path metric in a graph. Given a graph $G=(V,E)$, each customer lies in some vertex in $V$ and the customer's valuation of an item at vertex $u\in V$ equals $c_v-d_{vu}$, where $v$ is the customer's vertex, $c_v$ is the valuation of location $v$, and $d_{vu}$ is the shortest path distance between $v$ and $u$. Due to the properties of these specific valuations, the problem of finding revenue maximizing envy-free pricing admits a polynomial-time algorithm. The algorithm for this case was later refined by Salvatierra, Salvatierra, and Colonna~\cite{salvatierra2021optimally}. Chen and Deng~\cite{chen2014envy} proposed a polynomial-time algorithm for the case of the problem where every customer evaluates at most two items with positive valuation. They delineate the limitations of this assumption by illustrating the NP-hardness of the problem when some buyers express interest in at least three items.  Anshelevich, Kar, and Sekar~\cite{Anshelevich2015EnvyFreePI} present a polynomial-time constant approximation algorithm for the unit demand envy-free pricing problem in a large market with also specifically structured customer valuations. Aggarwal et al.~\cite{aggarwal2004algorithms} consider a market where, given customer specific budgets, customers purchase the highest priced yet affordable products. They derive approximation results for several cases of the problem. Rusmevichientong et al.~\cite{rusme2006minbuy} addressed a similar case with purchases at the lowest affordable prices. Under additional pricing constraints, this problem becomes solvable in polynomial time by dynamic programming.

There are also some relaxed notions of envy-free pricing. Chen and Rudra~\cite{chen2008walrasian} explore relaxed versions of the Walrasian equilibrium for single-minded auctions, in which the market clears and the number of envy-free buyers is maximized, in the weak version under the additional requirement that all winners are envy-free. Flammini, Mauro, and Tonelli~\cite{flammini2019social} restrict envy among buyers based on their underlying social graph in multi-unit markets, where copies of a single item are sold. They present hardness results and propose corresponding approximation algorithms. Additionally, they assume a bounded treewidth in these social graphs and leverage this in a polynomial-time algorithm.

Shioda, Tunçel, and Myklebust~\cite{Shioda2011MaximumUP} emphasize the essential mathematical aspects of the maximum utility model, framing it as a mixed-integer programming problem. They develop heuristics and valid cuts and extend the models to address various practical challenges encountered in applications. For the same model, Myklebust, Sharpe, and Tunçel~\cite{Myklebust2016EfficientHA} improve the heuristic algorithms. In this model, customers are grouped into segments based on characteristics or preferences, and each segment of customers is charged the same price for a given product.

Lastly, we highlight the recent trend in dynamic pricing, which aligns seamlessly with the framework of venue pricing: customers arrive over time, and the seller may adjust the prices between arrivals; see Cohen-Addad et al.~\cite{cohen2016invisible} and B\'erczi et al.~\cite{berczi2025envy}. In this paper, in contrast, we consider the static setting, in which all customers are present at once and the operator fixes one price per seat.

\paragraph{Contribution of this paper.}

The main message of this paper is that a natural geometric restriction turns a generally hard envy-free pricing problem into a structured discrete optimization problem. In the continuous model, the restriction yields a compact geometric representation of candidate solutions and leads to an FPTAS. A key component of the approximation analysis is a stability property of optimal pricing envelopes. Although rounding may substantially change individual payments and eliminate segments of the envelope, the aggregate revenue can be controlled through nonnegative marginal revenues that remain nonnegative when segments are removed. In the discrete model, the same representation is combined with capacity information induced by regular seat layouts. This results in an exact pseudo-polynomial dynamic program. Beyond the algorithms themselves, the paper highlights a structural bridge between envy-free pricing, geometric arrangements of valuation lines, and lattice-based counting of seat ranges. This identifies an efficiently approximable subclass of envy-free pricing induced by one-dimensional monotone decay, including both geometric and temporal models.

In Section~\ref{sec:sp-eto} we present the structural properties of solutions to the continuous problem. In Section~\ref{sec:cont_alg}, we present a fully polynomial-time approximation scheme for the continuous concentric uncapacitated envy-free pricing problem. Section~\ref{sec:disc_alg} proposes a pseudo-polynomial-time algorithm for the discrete concentric capacitated envy-free pricing problem, whose capacity input is derived for several regular seat layouts. Finally, Section~\ref{sec:conclusion} summarizes the paper and outlines the open problems for future research.

\paragraph{Basic Notation.}
We denote the sets of \emph{real numbers}, \emph{rational numbers}, \emph{integers}, and \emph{nonnegative integers} by \(\mathbb{R}\), \(\mathbb{Q}\), \(\mathbb{Z}\), and \(\mathbb{Z}_+\), respectively. Given a nonempty finite set \(A\subseteq\mathbb{Z}_{+}\), we write \(\gcd(A)\) for the greatest positive integer dividing every element of \(A\), and \(\operatorname{lcm}(A)\) for the least positive integer divisible by every element of \(A\). For \(A=\{a_1,\dots,a_k\}\) we also write \(\gcd(a_1,\dots,a_k)\) and \(\operatorname{lcm}(a_1,\dots,a_k)\). We write $\infty$ and $-\infty$ for positive and negative infinity, with the conventions $-\infty < a < \infty$ and $-\infty + a = -\infty$ for all $a \in \mathbb{R}$, and $\max \emptyset = -\infty$.
Points are denoted by $P = (x(P), y(P))$. Vectors are written in bold, e.g., $\mathbf{c} = (c_1, \ldots, c_k)$.

\section{Structural properties of the continuous problem}\label{sec:sp-eto}

We propose a number of structural results that will be useful for proving the correctness of the algorithm that follows. In this section, we show that there exists an optimal pricing and allocation that has a very specific geometric structure.

Remember that for every seat \(s\), its center point is \(\lambda(s)=(x(s),y(s))\) with \( x(s),y(s)\in \mathbb{R}\) and \(\|\lambda(s)\|_2\) is its distance to the origin. We refer to all seats at a distance \(x \geq 0\) from the origin as \emph{range} of \( x\), or formally, \( \text{range}(x)\coloneqq \{s \in \mathcal{S} \mid \|\lambda(s)\|_2 = x \} \). Furthermore, we define \emph{capacity} as \(\text{cap}(x) \coloneqq |\text{range}(x)| \).

\begin{lemma} \label{lemma:range_pricing}
Given an envy-free solution $(p,X)$, there exists an envy-free solution \((p',X)\) of the same revenue, such that \(p'(s) = p'(s')\) for all \(s,s'\in \text{range}(x)\), i.e., seats at the same distance from the origin have the same price.
\end{lemma}
\begin{proof}
	If no customer is allocated to $\text{range}(x)$, define the uniform price $p'$ for the range as $\max_{i \in \mathcal{N}} \bar{v}_i + 1$. No customer can afford this price, so the whole $\text{range}(x)$ stays empty and is uniformly priced. If there is at least one customer at $\text{range}(x)$ allocated at seat $s$, no other customer can be allocated at any other price to a seat in this range without envy. Thus, define the uniform price $p'$ for the range by $p(s)$.
\end{proof}

By Lemma~\ref{lemma:range_pricing}, it suffices to determine an optimal pricing for seat ranges. Given such prices, customers are indifferent between any two seats within a range. Consequently, the problem of allocating customers to seats reduces to allocating customers to seat ranges, while respecting the capacity of each range. To allow an intuitive overload on our notation, we redefine our problem definition in the following way. Consider a real number \(x \geq 0\). We define \(p(x)\) as the uniform price for each seat in the \(\text{range}(x)\). Similarly, let \(x_i \geq 0\) denote the range to which customer \(i\) is allocated. An allocation is feasible if, for every \(x \geq 0\), the capacity is not exceeded, that is, \(|\{i \in \mathcal{N} \mid x_i = x \}| \leq \text{cap}(x)\). The valuation and utility of customer \(i\) are redefined for distances. In other words, for every \(x \geq 0\), \(v_i(x) \coloneqq \bar{v}_i - \alpha_i x\) and \(u_i(x) \coloneqq v_i(x) - p(x)\). An allocation \(X\) is considered \emph{envy-free} if each customer is assigned a range that maximizes her utility.
The concepts of revenue and optimality naturally extend from these revised definitions.
Thus, in the remaining sections of the paper, we will focus on the pricing and allocation of ranges rather than individual seats. Throughout Sections~\ref{sec:sp-eto} and~\ref{sec:cont_alg} we study the continuous problem with $\mathcal{S} = \mathbb{R}^2$ and treat it as uncapacitated. Any number of customers may be allocated to the same distance, including the central seat. If distinct customers must occupy distinct points, small perturbations realize the same revenue up to an arbitrarily small loss, so the uncapacitated optimum is the supremum of the revenues in that setting.

Consider an envy-free solution \( (p, X) \) and let customer \( i \) be allocated at a distance \( x_i \) at a price \( p(x_i) \). Assume that we assign a customer to distance \(x\) with price \(p(x)\). In order to ensure that customer \(i\) is envy-free, we require that $\bar{v}_i - x_i\alpha_i - p(x_i) \geq \bar{v}_i - x\alpha_i - p(x)$, or equivalently, $p(x)\geq v_i(x) - u_i(x_i)$.
From a geometric standpoint, this means that customer \(i\) would experience envy if the pricing curve passed strictly below the line \(v_i(x) - u_i(x_i)\) at any distance \(x\), i.e., if some point \((x, p(x))\) lay in the open region below this line. We say that, given a solution, \(v_i(x) - u_i(x_i)\) is the \emph{envy-freeness threshold} of customer \(i\). For a non-winner, \(u_i(x_i) = 0\) and the threshold is \(v_i\) itself.

Further, we propose a number of technical lemmas that characterize envy-free solutions. These are used to restrict our solution space, which is subsequently exploited in our algorithms.

\begin{lemma}\label{lemma:non_increasing}
    Given an envy-free solution $(p,X)$, for any winners $i$ and $j$, it holds that if $x_i \leq x_j$, then $p(x_i) \geq p(x_j)$. In other words, the prices at the winners' positions are nonincreasing in the distance.
\end{lemma}

\begin{proof}
    Since allocation $X$ is envy-free, we deduce the following line of inequalities, implying the proposed claim
    \begin{align*}
        p(x_i) - p(x_j)
        {}&{}\geq
        p(x_i) - p(x_j) - \alpha_jx_j + \alpha_jx_i + \bar{v}_j - \bar{v}_j \\
        {}&{}=
        v_j(x_j)-p(x_j) - (v_j(x_i) - p(x_i))\\
        {}&{}=
        u_j(x_j) - u_j(x_i)\\
        {}&{}\geq
        0.
    \end{align*}
\end{proof}

\begin{lemma}\label{lemma:convex}
    Given an envy-free solution $(p,X)$, for any winners $i$, $j$ and $k$, where  $x_i < x_j < x_k$, we have
    \begin{equation*}
    \frac{p(x_i) - p(x_j)}{x_j - x_i}  \geq \frac{p(x_j)-p(x_k)}{x_k-x_j}.
    \end{equation*}
    In other words, the prices at the winners' positions form a convex sequence.
\end{lemma}
\begin{proof}
Observe that, by allocation $X$ being envy-free, $\bar{v}_j - \alpha_j x_j - p(x_j) \geq \bar{v}_j - \alpha_j x_i - p(x_i)$ and $\bar{v}_j - \alpha_j x_j - p(x_j) \geq \bar{v}_j - \alpha_j x_k - p(x_k)$. Since $x_j - x_i > 0$ and $x_k - x_j > 0$, rearranging these two inequalities yields
\[
    \frac{p(x_i) - p(x_j)}{x_j - x_i} \;\geq\; \alpha_j \;\geq\; \frac{p(x_j)-p(x_k)}{x_k-x_j},
\]
which proves the claim.
\end{proof}

\begin{lemma}\label{lemma:order_preserving}
    Given an envy-free solution $(p,X)$, for any winners $i$ and $j$ such that $\bar{v}_i > \bar{v}_j$, we have $x_i \leq x_j$. In other words, allocation $X$ is order-preserving.
\end{lemma}
\begin{proof}
    By general assumption on price deterioration rates, $\bar{v}_i > \bar{v}_j$ implies $\alpha_i - \alpha_j > 0$. Since allocation $X$ is envy-free, the following inequalities hold
    \begin{align*}
        (x_i-x_j)(\alpha_i-\alpha_j)
        {}&{} =
        (x_i-x_j)(\alpha_i-\alpha_j) + \bar{v}_i - \bar{v}_i + \bar{v}_j - \bar{v}_j + p(x_i) - p(x_i) +  p(x_j) - p(x_j) \\
        {}&{} =
        \bar{v}_i - \alpha_i x_j - p(x_j) - (\bar{v}_i - \alpha_i x_i - p(x_i)) \\
        {}&{} \quad + \bar{v}_j - \alpha_j x_i - p(x_i) - (\bar{v}_j - \alpha_j x_j- p(x_j))\\
        {}&{} =
        u_i(x_j) - u_i(x_i) + u_j(x_i) - u_j(x_j)\\
        {}&{} \leq
        0.
    \end{align*}
    Since $\alpha_i-\alpha_j > 0$, we immediately have $x_i \leq x_j$.
\end{proof}

The next lemma describes where the customers' utilities are maximized along an arbitrary nonincreasing, convex, piecewise linear pricing curve. We regard the point $(0, p(0))$, where $p$ meets the $y$-axis, as a breakpoint of $p$ whose left slope is $-\infty$, so that the slope of $p$ passes $-\alpha_h$ at this point for every customer $h$ who is steeper than the first segment.

\begin{lemma}\label{lemma:convex_allocation}
    Let $p$ be a nonincreasing, convex, piecewise linear pricing curve whose last segment lies on the $x$-axis. For every customer $h$, the utility $v_h - p$ is maximized precisely at the breakpoint of $p$ at which the slope of $p$ passes $-\alpha_h$ or, if $-\alpha_h$ is the slope of a segment of $p$, precisely on that segment.
\end{lemma}
\begin{proof}
    Since $v_h$ is affine and $p$ is convex, $v_h - p$ is concave and piecewise linear. On a segment of $p$ with slope $-s$ it has slope $s - \alpha_h$, which is positive if $s > \alpha_h$, zero if $s = \alpha_h$ and negative if $s < \alpha_h$. On the final segment on the $x$-axis it has slope $-\alpha_h < 0$. As the slopes of $p$ increase from left to right, $v_h - p$ increases up to the breakpoint at which the slope of $p$ passes $-\alpha_h$, is constant along a segment of slope $-\alpha_h$ if there is one, and decreases afterwards.
\end{proof}

The \emph{breakpoint allocation} of $p$ assigns every customer $h$ with nonnegative maximum utility to the breakpoint of $p$ at which the slope of $p$ passes $-\alpha_h$. If $p$ has a segment with slope $-\alpha_h$, she is assigned to its left endpoint instead. Every other customer is assigned to $\emptyset$. By Lemma~\ref{lemma:convex_allocation}, every customer with nonnegative maximum utility is thereby allocated to a point maximizing her utility. Additionally, every other customer has negative utility at every seat, so the breakpoint allocation is envy-free.

\begin{lemma}\label{lemma:piecewise_linear}
    There exists an optimal solution \((p,X)\) with the following properties.
    \begin{enumerate}
        \item[(a)] $p(x) = \max\{0,\ \max_{j \in \mathcal{W}} T_j(x)\}$ for all $x \geq 0$, where $T_j(x) \coloneqq v_j(x) - u_j(x_j)$ is the envy-freeness threshold of winner $j$. In particular, $p$ is nonincreasing, convex and piecewise linear with at most $n+1$ breakpoints, and every segment of $p$ with positive price is part of the threshold line $T_j$ of some winner $j$.
        \item[(b)] Every winner is located at $x = 0$ or at a breakpoint of $p$. More precisely, a winner $h$ whose threshold line $T_h$ contains a segment of $p$ is located at the left endpoint of that segment, and every other winner $h$ is located at the breakpoint where $-\alpha_h$ lies between the left and right slopes of $p$.
    \end{enumerate}
\end{lemma}
\begin{proof}
We first prove that statement (a) holds. Let $(p^*, X)$ be an optimal solution with set of winners $\mathcal{W}$. Note that $\mathcal{W} \neq \emptyset$, since allocating the central seat to customer~1 alone at price $\bar{v}_1$ is envy-free with positive revenue. For every winner $j \in \mathcal{W}$, let $u_j(x_j) = v_j(x_j) - p^*(x_j)$ be her utility under $p^*$ and $T_j(x) = v_j(x) - u_j(x_j)$, so that $T_j(x_j) = p^*(x_j)$. Define $p(x) \coloneqq \max\{0, \max_{j \in \mathcal{W}} T_j(x)\}$. Since $(p^*,X)$ is envy-free, $p^*(x) \geq T_j(x)$ for every winner $j$ and every $x$, so $p \leq p^*$ pointwise, and $p(x_j) \geq T_j(x_j) = p^*(x_j)$ gives $p(x_j) = p^*(x_j)$ for all $j \in \mathcal{W}$. Hence $(p,X)$ has the same revenue as $(p^*,X)$, and every winner $j$ is envy-free under $p$, because for all $x \geq 0$ $v_j(x_j) - p(x_j) = u_j(x_j) = v_j(x) - T_j(x) \geq v_j(x) - p(x)$.
Now let $H$ be the set of non-winners $h \notin \mathcal{W}$ with $v_h(x) - p(x) \geq 0$ for some $x$, and for every $h \in H$ let $x_h$ maximize $v_h(x) - p(x)$ over $x \geq 0$. Allocating every $h \in H$ to $x_h$ changes no price and no other customer's utility, so the resulting allocation is envy-free, and its revenue is $\mathrm{rev}(p^*, X) + \sum_{h \in H} p(x_h)$ with $p(x_h) \geq 0$ for all $h \in H$. By optimality, $p(x_h) = 0$ for all $h \in H$. We add $H$ to the winners and replace $p$ by $\max\{p, \max_{h \in H} T_h\}$. This changes neither the prices at the winners' seats nor the revenue, and it preserves $p \leq p^*$, as $p^* \geq v_h \geq T_h$ for all $h \in H$. The result is an optimal solution satisfying (a) in which all non-winners have negative utility everywhere. Finally, $p$ is the maximum of at most $n$ nonincreasing affine functions and the zero function, so it is nonincreasing, convex and piecewise linear with at most $n+1$ breakpoints.

We now prove that statement (b) holds. Let $h$ be a winner. The last segment of $p$ lies on the $x$-axis, as every $T_j$ is decreasing, so by Lemma~\ref{lemma:convex_allocation} the utility $v_h - p$ is maximized exactly at the breakpoint of $p$ at which the slope of $p$ passes $-\alpha_h$ or, if $-\alpha_h$ is the slope of a segment of $p$, exactly on that segment. By envy-freeness, $x_h$ is such a maximizer. Every segment of $p$ with positive price lies on the threshold line $T_i$ of some winner $i$ and has slope $-\alpha_i$. Since the $\alpha_i$ are distinct, a segment of $p$ with slope $-\alpha_h$ lies on $T_h$. Hence, if $T_h$ contains no segment of $p$, then $x_h$ is the breakpoint at which $-\alpha_h$ lies between the left and right slopes of $p$. If $T_h$ contains a segment of $p$, then $h$ is indifferent between all points of this segment, so moving her to its left endpoint keeps the allocation envy-free and, as $p$ is nonincreasing, does not decrease the revenue. By optimality, we may therefore assume that every such winner is located at the left endpoint of her segment.
\end{proof}

Let \(V = \{v_1, \ldots, v_n\}\) be the set of \emph{valuation lines}, where \(v_i(x) = \bar{v}_i - \alpha_i x\) for \(i \in \mathcal{N}\). We write $v_0$ for the $y$-axis and $v_{n+1}$ for the $x$-axis. By Lemma~\ref{lemma:piecewise_linear}, there exists an optimal price function with a distinctive structure: a nonincreasing, convex, piecewise linear function with at most $n+1$ breakpoints whose segments with positive price are each parallel to some valuation line \( v \in V \), and whose winners are located at breakpoints. The algorithms of the following sections search over functions of this form.

\section{An algorithm for the continuous concentric envy-free pricing problem} \label{sec:cont_alg}

In this section, we present a fully polynomial time approximation scheme (FPTAS) algorithm to the continuous concentric envy-free pricing problem. For $\varepsilon>0$, an \emph{FPTAS} is a $(1-\varepsilon)$-approximation algorithm running in time polynomial in the input size and $1/\varepsilon$.
Before we discuss the algorithm, Section~\ref{sec:characterizingContinuous} introduces the finite set of pricing curves over which the dynamic program searches, built from lowered valuation lines, and determines the customers allocated at each breakpoint of such a curve. The algorithm is presented in Section~\ref{sec:algorithmContinuous} and analyzed in Section~\ref{sec:analysisContinuous}. For the continuous variant, we assume that multiple customers can be allocated to one single point, i.e., we deal with an \emph{uncapacitated} envy-free pricing problem.

Note that the complexity status of the continuous concentric envy-free pricing problem remains open. We first motivate the use of an approximation scheme.
There are two natural, naive and computationally expensive solution approaches to the problem.

First, one can guess an optimal set of winners, and then solve the pricing problem in polynomial time by using a straightforward linear programming formulation below. Unfortunately, it is unclear how to guess the set of winners, and enumeration of all possible sets is exponential in $n$. The linear program solving the continuous concentric envy-free pricing problem for a given set of winners $\mathcal{W}$ can be formulated as follows.
Let $p_i$ and $x_i$ be the decision variables for the price and the position of winner $i \in \mathcal{W}$.

\begin{alignat}{2}
        \max &\sum_{i\in \mathcal{W}} p_i  &&\label{eq:Obj}\\
        \text{s.t.}
        &\quad \bar{v}_i-\alpha_ix_i - p_i \geq\bar{v}_i- \alpha_ix_j - p_j, &&\quad  i,j \in \mathcal{W}, i \neq j\label{eq:efConstr}\\
        &\quad 0 \geq \bar{v}_i - \alpha_ix_j - p_j, &&\quad i \in \mathcal{N}\setminus \mathcal{W},\ j \in \mathcal{W} \label{eq:nonwinners}\\
        &\quad \bar{v}_i -\alpha_ix_i - p_i \geq 0, &&\quad i \in \mathcal{W}
        \label{eq:budgetConstr}\\
        &\quad p_i \geq 0, &&\quad i \in \mathcal{W} \label{eq:non-negative_p}\\
        &\quad x_i \geq 0, &&\quad i \in \mathcal{W}. \label{eq:non-negative_x}
\end{alignat}
    Objective~\eqref{eq:Obj} reads that we maximize the total contribution from all winners. Constraint~\eqref{eq:efConstr} enforces that winners are envy-free as the utility of any winner at her price and location is not less than the utility at any other winner's price and location. Constraint~\eqref{eq:nonwinners} guarantees that non-winners have nonpositive utility. This is weaker than strict participation, but in the uncapacitated problem this is without loss of generality. A non-winner with zero maximum utility can be allocated to a point that maximizes her utility without changing the price or utility of any other customer. In Constraint~\eqref{eq:budgetConstr}, we ensure that winners have nonnegative utility for their respective allocation. Finally, Constraints~\eqref{eq:non-negative_p} and~\eqref{eq:non-negative_x} enforce the nonnegativity of the continuous decision variables.
As mentioned above, this linear program yields an exact solution to the continuous concentric envy-free pricing problem for a given set of winners $\mathcal{W}$, where the prices at all other distances are set to $\max\{0,\ \max_{j \in \mathcal{W}}[p_j + \alpha_j(x_j - x)],\ \max_{i \notin \mathcal{W}} v_i(x)\}$, so that winners face only their own threshold lines and non-winners have nonpositive utility at every seat, but the set of winners is not known in advance.

The second approach would be to limit the number of breakpoints of the optimal pricing curve in Lemma~\ref{lemma:piecewise_linear}. Then, one might hope to solve the problem using the structural properties from Section~\ref{sec:sp-eto} to limit the search space of an optimal solution to a polynomial-size set of potentially optimal prices and allocations. For instance, if the breakpoints of the optimal pricing curve in Lemma~\ref{lemma:piecewise_linear} always coincided with intersections of the original valuation lines in $V$, a dynamic program over these $O(n^2)$ candidate breakpoints would find an optimal solution in polynomial time.
However, as illustrated by the instance in Figure~\ref{fig:example}, breakpoints of an optimal pricing curve do not necessarily lie at these intersections, but also at intersections of lowered valuation lines. This phenomenon is easily explainable by means of the linear program above: the tight constraints in the optimal solution to the linear program are not necessarily Constraints~\eqref{eq:nonwinners}~and~\eqref{eq:budgetConstr}, but it might also be the envy-freeness Constraint~\eqref{eq:efConstr}. Just as it is expensive to enumerate the sets of winners, it is also computationally expensive to enumerate the sets of tight constraints in the linear program. Hence, the constructed FPTAS is the first positive signal that the problem still can be tackled in reasonable time and a practical tool to get nearly-optimal pricing and allocation in polynomial time.

\begin{figure}[t]
  \centering

  \begin{subfigure}[t]{0.49\textwidth}
    \centering
    \begin{tikzpicture}
      \begin{axis}[
        width=\linewidth, height=0.7\linewidth,
        axis lines=left,
        xlabel={\(x\)}, ylabel={\(p\)},
        xmin=0, xmax=5,
        ymin=0, ymax=22,
        xtick={0,1,2,3,4,5},
        ytick={0,5,10,15,20},
        grid=none
      ]
        \addplot[thick, domain=0:2] {20 - 10*x};

        \addplot[thick, dashed, domain=0:3.2] {8 - 2.5*x};

        \addplot[thick, densely dotted, domain=0:14/3] {7 - 1.5*x};

        \addplot[thick, dash dot, domain=0:5] {2 - 0.1*x};
      \end{axis}
    \end{tikzpicture}
    \caption{The valuation lines $v_i(x) = \bar v_i - \alpha_i x$ of the four customers, $v_1$ solid, $v_2$ dashed, $v_3$ dotted and $v_4$ dash-dotted.}
    \label{fig:examplea}
  \end{subfigure}
  \hfill
  \begin{subfigure}[t]{0.49\textwidth}
    \centering
    \begin{tikzpicture}
      \begin{axis}[
        width=\linewidth, height=0.7\linewidth,
        axis lines=left,
        xlabel={\(x\)}, ylabel={\(p\)},
        xmin=0, xmax=5,
        ymin=0, ymax=22,
        xtick={0,1,2,3,4,5},
        ytick={0,5,10,15,20},
        grid=none,
        legend style={draw=none,fill=none},
        legend pos=north east
      ]
        \addplot[thick, domain=0:2] {20 - 10*x};

        \addplot[thick, dashed, domain=0:3.2] {8 - 2.5*x};

        \addplot[thick, densely dotted, domain=0:14/3] {7 - 1.5*x};

        \addplot[thick, dash dot, domain=0:5] {2 - 0.1*x};

        \path[name path=axis0] (axis cs:0,0) -- (axis cs:5,0);

        \addplot[name path=T1, domain=0:2, draw=none] {20 - 10*x};
        \addplot[fill=black, fill opacity=0.20, draw=none] fill between[of=axis0 and T1];

        \addplot[name path=T2, domain=0:3.2, draw=none] {8 - 2.5*x};
        \addplot[fill=black, fill opacity=0.20, draw=none] fill between[of=axis0 and T2];

        \addplot[name path=T3, domain=0:64/15, draw=none] {32/5 - (3/2)*x};
        \addplot[fill=black!60!black, fill opacity=0.20, draw=none] fill between[of=axis0 and T3];

        \addplot[name path=T4, domain=0:5, draw=none] {2 - 0.1*x};
        \addplot[fill=black, fill opacity=0.20, draw=none] fill between[of=axis0 and T4];

        \addplot[only marks, mark=*, mark size=1.5pt]
          coordinates {(0,20) (8/5,4) (8/5,4) (22/7,59/35)};

        \node[anchor=east] at (axis cs:0,20) {};
        \node[anchor=west] at (axis cs:8/5,4) {};
        \node[anchor=west, yshift=-10pt] at (axis cs:8/5,4) {};
        \node[anchor=west] at (axis cs:22/7,59/35) {};
      \end{axis}
    \end{tikzpicture}
    \caption{The optimal solution. Dots mark the price--distance points $(x_i,p(x_i))$ of the four customers, where customers 2 and 3 share one dot. The shaded region of customer~$i$ consists of the points $(x,p)$ on or below her envy-freeness threshold, that is, with $p \leq v_i(x) - u_i(x_i)$. The upper boundary of the union of the four regions is the pricing curve $p$.}
    \label{fig:exampleb}
  \end{subfigure}

    \caption{Example instance of the continuous concentric envy-free pricing problem with four customers, $(\bar v_1,\alpha_1)=(20,10)$, $(\bar v_2,\alpha_2)=(8,2.5)$, $(\bar v_3,\alpha_3)=(7,1.5)$ and $(\bar v_4,\alpha_4)=(2,0.1)$. Enumerating all candidate winner sets and solving the linear program~\eqref{eq:Obj}--\eqref{eq:non-negative_x} for each yields the optimal envy-free solution. All four customers are winners and are allocated at the price--distance points $(x_1,p(x_1))=(0,20)$, $(x_2,p(x_2))=(x_3,p(x_3))=(\tfrac{8}{5},4)$ and $(x_4,p(x_4))=(\tfrac{22}{7},\tfrac{59}{35})$, and the total revenue is $\mathrm{rev}(p,X)=\tfrac{1039}{35}\approx 29.69$.}
  \label{fig:example}
\end{figure}

\subsection{Characterizing and encoding continuous solutions} \label{sec:characterizingContinuous}

Recall that \(V = \{v_1, \ldots, v_n\}\) is the set of valuation lines.
We denote an \emph{$\ell$-lowered valuation line} by $v_{i,\ell}=\frac{\bar{v}_i}{(1+\delta)^\ell}- \alpha_i x$, where $\delta \coloneqq \frac{\varepsilon/2}{1-\varepsilon/2}$ is a \emph{geometric scaling parameter}, i.e., $\frac{1}{1+\delta} = 1 - \frac{\varepsilon}{2}$, with $\varepsilon \in (0, 1)$ the \emph{accuracy parameter} of the FPTAS, and $\ell$ is a counter for lowered valuation lines.
Note that $v_i = v_{i,0}$. We define the \emph{set of all lowered valuation lines} $L$ as
\[
L \coloneqq \left\{ v_{i,\ell} \;\middle|\; i \in \mathcal{N},\ \ell \in \mathbb{Z}_+,\ \frac{\bar{v}_i}{(1+\delta)^\ell}\geq \tau \right\} \cup \{\, x = 0 \,\} \cup \{\, y = 0 \,\},
\]
where $\tau \coloneqq \frac{\varepsilon\, V_{\max}}{2n(1+\delta)}$ and $V_{\max} \coloneqq \max_{i \in \mathcal{N}} \bar{v}_i$.
The threshold $\tau$ discards only lines whose intercept is negligible compared to the optimal revenue, which is at least $V_{\max}$. Since $\bar{v}_i \leq V_{\max}$, every customer has at most $\frac{\log(2n(1+\delta)/\varepsilon)}{\log(1+\delta)} + 1$ lowered valuation lines, so that $|L| = O\big(n \frac{\log(n/\varepsilon)}{\log(1+\delta)}\big)$. Note that this bound does not depend on the valuations. Figure~\ref{fig:lowered_lines} shows the set $L$ for a small instance.

\begin{figure}[t]
  \centering
  \begin{subfigure}[t]{0.49\textwidth}
    \centering
    \begin{tikzpicture}[x=0.1316\linewidth, y=0.0624\linewidth, font=\footnotesize]
      \useasboundingbox (-0.9,-0.9) rectangle (6.7,9.3);
      \draw[->] (0,0) -- (6.5,0) node[right] {$x$};
      \draw[->] (0,0) -- (0,9.0) node[above] {$p$};
      \draw[gray, thin, dashed] (0,0.5) -- (6.5,0.5);
      \node[anchor=east] at (-0.08,0.5) {$\tau$};
      \draw[gray, thin] (0,6.0000) -- (2.0000,0);
      \draw[gray, thin] (0,4.5000) -- (1.5000,0);
      \draw[gray, thin] (0,3.3750) -- (1.1250,0);
      \draw[gray, thin] (0,2.5312) -- (0.8438,0);
      \draw[gray, thin] (0,1.8984) -- (0.6328,0);
      \draw[gray, thin] (0,1.4238) -- (0.4746,0);
      \draw[gray, thin] (0,1.0679) -- (0.3560,0);
      \draw[gray, thin] (0,0.8009) -- (0.2670,0);
      \draw[gray, thin] (0,0.6007) -- (0.2002,0);
      \draw[very thick] (0,8.0000) -- (2.6667,0);
      \draw[very thick] (0,5.6000) -- (4.6667,0);
      \draw[very thick] (0,3.0000) -- (6.0000,0);
      \node[anchor=east] at (-0.08,8) {$\bar{v}_1$};
      \node[anchor=east] at (-0.08,6) {$\frac{\bar{v}_1}{1+\delta}$};
      \node[anchor=east] at (-0.08,4.5) {$\frac{\bar{v}_1}{(1+\delta)^2}$};
      \node[anchor=south west, inner sep=1.5pt] at (0.5,6.6) {$v_1$};
      \node[anchor=south west, inner sep=1.5pt] at (2.75,2.5) {$v_2$};
      \node[anchor=south west, inner sep=1.5pt] at (4.9,0.7) {$v_3$};
    \end{tikzpicture}
    \caption{The valuation lines $v_1$, $v_2$, $v_3$ (thick) and the lowered valuation lines $v_{1,\ell}$ of customer~1 (thin), with intercepts $\bar{v}_1/(1+\delta)^{\ell}$ for $\ell = 1, \ldots, 9$. The next intercept $\bar{v}_1/(1+\delta)^{10}$ lies below $\tau$ and is discarded.}
    \label{fig:lowered_lines_a}
  \end{subfigure}
  \hfill
  \begin{subfigure}[t]{0.49\textwidth}
    \centering
    \begin{tikzpicture}[x=0.1316\linewidth, y=0.0624\linewidth, font=\footnotesize]
      \useasboundingbox (-0.9,-0.9) rectangle (6.7,9.3);
      \draw[->] (0,0) -- (6.5,0) node[right] {$x$};
      \draw[->] (0,0) -- (0,9.0) node[above] {$p$};
      \draw[gray, thin, dashed] (0,0.5) -- (6.5,0.5);
      \node[anchor=east] at (-0.08,0.5) {$\tau$};
      \draw[gray, thin] (0,6.0000) -- (2.0000,0);
      \draw[gray, thin] (0,4.5000) -- (1.5000,0);
      \draw[gray, thin] (0,3.3750) -- (1.1250,0);
      \draw[gray, thin] (0,2.5312) -- (0.8438,0);
      \draw[gray, thin] (0,1.8984) -- (0.6328,0);
      \draw[gray, thin] (0,1.4238) -- (0.4746,0);
      \draw[gray, thin] (0,1.0679) -- (0.3560,0);
      \draw[gray, thin] (0,0.8009) -- (0.2670,0);
      \draw[gray, thin] (0,0.6007) -- (0.2002,0);
      \draw[gray, thin] (0,4.2000) -- (3.5000,0);
      \draw[gray, thin] (0,3.1500) -- (2.6250,0);
      \draw[gray, thin] (0,2.3625) -- (1.9688,0);
      \draw[gray, thin] (0,1.7719) -- (1.4766,0);
      \draw[gray, thin] (0,1.3289) -- (1.1074,0);
      \draw[gray, thin] (0,0.9967) -- (0.8306,0);
      \draw[gray, thin] (0,0.7475) -- (0.6229,0);
      \draw[gray, thin] (0,0.5606) -- (0.4672,0);
      \draw[gray, thin] (0,2.2500) -- (4.5000,0);
      \draw[gray, thin] (0,1.6875) -- (3.3750,0);
      \draw[gray, thin] (0,1.2656) -- (2.5312,0);
      \draw[gray, thin] (0,0.9492) -- (1.8984,0);
      \draw[gray, thin] (0,0.7119) -- (1.4238,0);
      \draw[gray, thin] (0,0.5339) -- (1.0679,0);
      \draw[very thick] (0,8.0000) -- (2.6667,0);
      \draw[very thick] (0,5.6000) -- (4.6667,0);
      \draw[very thick] (0,3.0000) -- (6.0000,0);
      \node[anchor=south west, inner sep=1.5pt] at (0.5,6.6) {$v_1$};
      \node[anchor=south west, inner sep=1.5pt] at (2.75,2.5) {$v_2$};
      \node[anchor=south west, inner sep=1.5pt] at (4.9,0.7) {$v_3$};
    \end{tikzpicture}
    \caption{The set $L$: the $26$ lowered valuation lines of the three customers and the two axes. Together with the axes, the lines have $139$ intersection points in the nonnegative quadrant, which form the set $I$.}
    \label{fig:lowered_lines_b}
  \end{subfigure}
  \caption{The lowered valuation lines for $\varepsilon = 1/2$, i.e., $\frac{1}{1+\delta} = \frac{3}{4}$, and the three customers with valuation lines $v_1 = 8 - 3x$, $v_2 = 5.6 - 1.2x$ and $v_3 = 3 - 0.5x$. The threshold $\tau = \varepsilon V_{\max} / (2n(1+\delta)) = 1/2$ is dashed.}
  \label{fig:lowered_lines}
\end{figure}

Let \(I\) be the set of all intersections of non-parallel lines in $L$ that lie in the nonnegative quadrant, i.e., \(I \coloneqq \{l \cap l' \mid l,l'\in L \text{ non-parallel},\ x(l \cap l') \geq 0,\ y(l \cap l') \geq 0\} \), where for non-parallel lines $l$ and $l'$ we write $l \cap l'$ for their intersection point. If more than two lines of $L$ pass through one point, we treat each pair of lines through it as a separate element of $I$. All statements below remain valid verbatim in this case. For simplicity, we therefore assume that no three lines of $L$ meet at one point, i.e., that the lines of $L$ are in general position. Since $|L| = O(n \frac{\log (n/\varepsilon)}{\log (1+\delta)})$, the cardinality of $I$ is $O(n^2 \frac{\log^2 (n/\varepsilon)}{\log^2 (1+\delta)} ).$ With the convention $v_{0,\ell} \coloneqq v_0$ and $v_{n+1,\ell} \coloneqq v_{n+1}$ for all $\ell$, every point of $I$ is an intersection $v_{i,\ell} \cap v_{j,\ell'}$ for some $0 \leq i < j \leq n+1$ and some $\ell, \ell' \in \mathbb{Z}_+$.

\begin{lemma}\label{lemma:breakpoint_customers}
    Let $p$ be a nonincreasing, convex, piecewise linear pricing curve whose segments are lines of $L$ and whose last segment lies on the $x$-axis. The breakpoint allocation of $p$ allocates at a breakpoint $P = v_{i,\ell} \cap v_{j,\ell'}$ with $i < j$ exactly the customers $h$ with $i < h \leq j$ and $v_h(x(P)) \geq y(P)$.
\end{lemma}
\begin{proof}
    Let $P = v_{i,\ell} \cap v_{j,\ell'}$ with $i < j$ be a breakpoint of $p$. Then the segment of $p$ left of $P$ has slope $-\alpha_i$ and the segment right of $P$ has slope $-\alpha_j$, so the slope of $p$ passes $-\alpha_h$ at $P$ if and only if $\alpha_j \leq \alpha_h < \alpha_i$. The case $\alpha_h = \alpha_j$ is included because $P$ is the left endpoint of the segment on $v_{j,\ell'}$, and the case $\alpha_h = \alpha_i$ is excluded because $P$ is the right endpoint of the segment on $v_{i,\ell}$. Since $\alpha_1 > \alpha_2 > \dots > \alpha_n$, this is equivalent to $i < h \leq j$. Hence the breakpoint allocation allocates customer $h$ at $P$ if and only if $i < h \leq j$ and her maximum utility, which is her utility at $P$ by Lemma~\ref{lemma:convex_allocation}, is nonnegative, i.e., $v_h(x(P)) \geq y(P)$.
\end{proof}

\subsection{Algorithm}\label{sec:algorithmContinuous}
Given $\varepsilon \in (0, 1)$, we design a dynamic programming algorithm that computes a $(1-\varepsilon)$-approximate solution to the continuous concentric envy-free pricing problem. Its analysis in Section~\ref{sec:analysisContinuous} shows that it is an FPTAS. The general idea of the algorithm is to construct a convex piecewise-linear pricing curve using the geometric scaling grid of the lowered valuation lines.

Recall that \(L = \{v_0, v_1, \ldots, v_n, v_{n+1}, v_{1,1}, \ldots, v_{n,1}, v_{1,2}, \ldots \}\) is the set of $O(n \frac{\log (n/\varepsilon)}{\log (1+\delta)} )$ lowered valuation lines in the plane, plus the two axes $v_0$ and $v_{n+1}$, that the $x$- and $y$-coordinates of a point $P\in \mathbb{R}^2$ are $x(P)$ and $y(P)$, and that the customers are indexed in decreasing order of their valuation at the origin. Let $I_y \coloneqq \{P \in I \mid x(P) = 0\}$ be the set of intersection points on the $y$-axis.

The dynamic program allocates the customers by the breakpoint allocation, so every winner is located at a breakpoint of the pricing curve. Let $P = v_{i,\ell}\cap v_{j,\ell'}$ with $i<j$ be a breakpoint of the pricing curve. By convexity, the segment of the curve to the left of $P$ lies on the steeper line $v_{i,\ell}$ and the segment to the right of $P$ lies on $v_{j,\ell'}$. Hence, by Lemma~\ref{lemma:breakpoint_customers}, the set of customers allocated at $P$ is given by
\[N(P)
\coloneqq
\{h\in\mathcal N \mid
v_h(x(P))\ge y(P) \text{ and } i<h\le j\},\]
where $v_h(x) = \bar{v}_h-\alpha_hx$. This set contains customers \(h \in \mathcal{N}\) whose valuation line is above point $P$, i.e., $v_h(x(P)) \geq y(P)$, and whose utility along the curve is maximized at $P$, because the slope of the curve passes $-\alpha_h$ there. By the definition of the breakpoint allocation, customer $j$ herself is allocated at the left endpoint $P$ of her segment. Therefore, the revenue generated from the price and allocation of customers at point $P$ equals $R(P) \coloneqq y(P)\cdot |N(P)|$, which is the price $y(P)$ at allocation point $P$ times the number of customers allocated at that point.

Now, we construct a dynamic programming table. Its states are the points $P \in I$, and the value $D(P)$ represents the maximum revenue generated by all customers allocated at a distance from $0$ up to and including $x(P)$, given that $P$ is a breakpoint of the envy-free pricing curve.

The table is initialized with $D(P) \coloneqq j \cdot y(P)$ for every point $P = v_0 \cap v_{j,\ell'} \in I_y$ on the $y$-axis: all customers $h \leq j$ are allocated at $P$, since their valuation lines are at least as steep as the first segment and $\bar{v}_h \geq \bar{v}_j \geq y(P)$. For the origin $P = v_0 \cap v_{n+1}$ we set $D(P) \coloneqq 0$, and $D(P) \coloneqq -\infty$ for all other points.

The dynamic programming table is updated using the following recursive relation. We proceed in increasing order of the $x$-coordinates $x(P)$ of the points $P\in I$. Assume that all values of the dynamic programming table up to, but not including, $P\in I$ are filled in. Let point $P \in I \setminus I_y$ be the intersection of two lines $v_{i,\ell}, v_{j, \ell'} \in L$ such that $1 \leq i<j \leq n+1$ and $\ell, \ell' \geq 0$, i.e., the slope of $v_{i,\ell}$ is steeper than the slope of $v_{j,\ell'}$. By construction, the preceding breakpoint $P'$ must be on valuation line $v_{i,\ell}$ and satisfy $x(P')<x(P)$. Moreover, by Lemma~\ref{lemma:convex}, an envy-free solution implies a convex pricing curve and, therefore, $P'$ must be an intersection of $v_{i,\ell}$ and a steeper lowered valuation line, i.e., $v_{k, \ell''}$ with $k<i$ and $\ell''\geq 0$. Thus, all potential preceding breakpoints of $P$ form the set $\operatorname{prec}(P) \coloneqq \{P'\in I \mid P'= v_{k,\ell''} \cap v_{i,\ell},\ k< i,\ x(P') < x(P)\}$. Then, the revenue generated from all customers allocated up to and including breakpoint $P$ is determined by
\[
D(P)
=
R(P)+
\max_{P'\in\operatorname{prec}(P)}D(P').
\]

Finally, the revenue is calculated with \(\max_{P\in I} D(P)\). The dynamic program is defined by its initialization and its recursion. Its result is the maximum revenue over all nonincreasing convex piecewise linear pricing curves whose segments are lines of $L$. We refer to this dynamic program as Algorithm~1.

\subsection{Analysis}\label{sec:analysisContinuous}
In this subsection, we show that Algorithm~1 is an FPTAS. In Lemma~\ref{lemma:dp_sound}, we first show that Algorithm~1 returns the revenue of an envy-free solution. The approximation guarantee is then established in Lemmas~\ref{lemma:linear_revenue} to~\ref{lemma:deformation}. Theorem~\ref{thm:fptas} collects these results and bounds the running time and the space requirement of the algorithm.

\begin{lemma}\label{lemma:dp_sound}
    Algorithm~1 returns the revenue of an envy-free solution.
\end{lemma}
\begin{proof}
    The returned value $\max_{P \in I} D(P)$ is finite and attained by a sequence $P_0, \ldots, P_r$ of points of $I$ with $P_0 \in I_y$ and $P_{a-1} \in \operatorname{prec}(P_a)$ for $a = 1, \ldots, r$, so that the indices of the defining lines and the $x$-coordinates increase strictly along the sequence. The polygonal curve through these points, extended along the last line to the $x$-axis and continued along it, is therefore a nonincreasing, convex, piecewise linear pricing curve whose segments are lines of $L$. Its breakpoint allocation is envy-free, and by Lemma~\ref{lemma:breakpoint_customers} it collects revenue~$R(P_a)$ at point~$P_a$ for $a = 0, \ldots, r$ and no revenue on the $x$-axis. By the initialization and the recursion, these amounts sum to $\sum_{a=0}^{r} R(P_a) = D(P_r)$, so the value returned by Algorithm~1 is the revenue of this envy-free solution.
\end{proof}

We now turn to the approximation guarantee. Throughout the remainder of this subsection, let $(p^*, X^*)$ be the optimal solution of Lemma~\ref{lemma:piecewise_linear}, with set of winners $\mathcal{W}$. Thus $p^*(x) = \max\{0, \max_{j \in \mathcal{W}} T_j(x)\}$ is the upper envelope of the $x$-axis and of the envy-freeness threshold lines $T_j(x) = (\bar{v}_j - u_j(x_j)) - \alpha_j x$ of the winners. It is nonincreasing, convex and piecewise linear with at most $n+1$ breakpoints. Additionally, every segment of $p^*$ with positive price is part of the threshold line $T_j$ of some winner $j$ and hence parallel to $v_j$, and every winner is located at $x = 0$ or at a breakpoint. We write $\mathrm{rev}(p^*) \coloneqq \mathrm{rev}(p^*, X^*)$ for its revenue. For every other pricing curve $p$ considered below, $\mathrm{rev}(p)$ denotes the revenue of its breakpoint allocation. Recall that $\delta = \frac{\varepsilon/2}{1-\varepsilon/2}$, i.e., $\frac{1}{1+\delta} = 1 - \frac{\varepsilon}{2}$, and that $\tau = \frac{\varepsilon V_{\max}}{2n(1+\delta)}$ is a lower bound on the intercepts of the lines in $L$.

Let $\sigma_1, \ldots, \sigma_m$ be the segments of $p^*$ with positive price in increasing order of $x$, and for $k = 1, \ldots, m$ let $j_k \in \mathcal{W}$ be a winner with $\sigma_k \subseteq T_{j_k}$, the \emph{owner} of $\sigma_k$. We write $T_{j_k}(x) = c_k - \beta_k x$ with $\beta_k \coloneqq \alpha_{j_k}$, so that $c_k = \bar{v}_{j_k} - u_{j_k}(x_{j_k}) \leq \bar{v}_{j_k}$. Since $p^*$ is convex and nonincreasing, $\beta_1 > \beta_2 > \cdots > \beta_m$, and since the flatter of two consecutive segments lies below the steeper one to the left of their intersection, $c_1 > c_2 > \cdots > c_m > 0$. We append the $x$-axis as segment $\sigma_{m+1}$ with $c_{m+1} \coloneqq 0$ and $\beta_{m+1} \coloneqq 0$, and we set $\beta_0 \coloneqq \infty$. Let $Q_0 \coloneqq (0, c_1)$ be the point where $p^*$ meets the $y$-axis and let $Q_k \coloneqq \sigma_k \cap \sigma_{k+1}$ for $k = 1, \ldots, m$ be the breakpoints of $p^*$. The last breakpoint $Q_m$ lies on the $x$-axis. By Lemmas~\ref{lemma:convex_allocation} and~\ref{lemma:piecewise_linear}(b), the set of winners located at $Q_k$ is
\[
    W_k \coloneqq \{ j \in \mathcal{W} \mid \beta_{k+1} \leq \alpha_j < \beta_k \}, \qquad k = 0, \ldots, m,
\]
where the owner $j_{k+1}$ of $\sigma_{k+1}$ is located at the left endpoint $Q_k$ of her segment. The sets $W_0, \ldots, W_m$ partition $\mathcal{W}$, and we write $\omega_k \coloneqq |W_k|$.

In the analysis, we compare $p^*$ with pricing curves that arise from $p^*$ by discarding some of its segments and lowering the remaining ones. For a nonempty index set $K \subseteq \{1, \ldots, m\}$ and intercepts $c'_k > 0$, $k \in K$, we call the upper envelope of the lines $y = c'_k - \beta_k x$, $k \in K$, and the $x$-axis the \emph{envelope with index set $K$ and intercepts $\mathbf{c}' = (c'_k)_{k \in K}$}. We say that the line of $k \in K$ \emph{appears} on the envelope if it contributes a segment of positive length to it. In $K \cup \{0, m+1\}$, let $k^+$ denote the successor of $k \in K \cup \{0\}$ and $k^-$ the predecessor of $k \in K$. The \emph{groups} of the envelope are
\[
    W^K_k \coloneqq W_k \cup W_{k+1} \cup \cdots \cup W_{k^+ - 1} = \{ j \in \mathcal{W} \mid \beta_{k^+} \leq \alpha_j < \beta_k \}, \qquad k \in K \cup \{0\},
\]
with sizes $\omega^K_k \coloneqq |W^K_k|$, and they partition $\mathcal{W}$. The \emph{marginal revenues} of the envelope are
\begin{equation}\label{eq:coefficients}
    B^K_k \coloneqq \frac{\omega^K_{k^-}\, \beta_{k^-}}{\beta_{k^-} - \beta_k} - \frac{\omega^K_k\, \beta_{k^+}}{\beta_k - \beta_{k^+}}, \qquad k \in K,
\end{equation}
where the first fraction is to be read as $\omega^K_0$ if $k^- = 0$, as $\beta_0 = \infty$, and the second fraction vanishes if $k^+ = m+1$, as $\beta_{m+1} = 0$. An envelope with index set $K = \{1, \ldots, m\}$ is called \emph{full}. The full envelope with intercepts $\mathbf{c} \coloneqq (c_1, \ldots, c_m)$ is $p^*$ itself. For full envelopes, $W^K_k = W_k$, and we write $B_k \coloneqq B^K_k$ and $p_{\mathbf{c}'}$ for the full envelope with intercepts $\mathbf{c}'$. Figure~\ref{fig:envelope_coefficients} illustrates these definitions.

\begin{figure}[t]
  \centering
  \begin{subfigure}[t]{0.49\textwidth}
    \centering
    \begin{tikzpicture}[x=0.1316\linewidth, y=0.0624\linewidth, font=\footnotesize]
      \useasboundingbox (-0.9,-0.9) rectangle (6.7,9.3);
      \draw[->] (0,0) -- (6.5,0) node[right] {$x$};
      \draw[->] (0,0) -- (0,9.0) node[above] {$p$};
      \draw[gray, thin] (0,8) -- (2.667,0);
      \draw[gray, thin] (0,5.6) -- (4.667,0);
      \draw[gray, thin] (0,3) -- (6,0);
      \draw[gray, thin, dotted] (0,6.667) -- (3.333,0);
      \draw[gray, thin, dotted] (0,4.114) -- (5.143,0);
      \node[anchor=east] at (-0.08,8) {$c_1$};
      \node[anchor=east] at (-0.08,5.6) {$c_2$};
      \node[anchor=east] at (-0.08,3) {$c_3$};
      \draw[very thick] (0,8) -- (1.333,4) -- (3.714,1.143) -- (6,0) -- (6.5,0);
      \fill (0,8) circle (1.6pt);
      \fill (1.333,4) circle (1.6pt);
      \fill (3.714,1.143) circle (1.6pt);
      \fill (6,0) circle (1.6pt);
      \node[anchor=west, inner sep=2pt] at (0.8,6.3) {$c_1 - \beta_1 x$};
      \node[anchor=south west, inner sep=2pt] at (2.45,2.85) {$c_2 - \beta_2 x$};
      \node[anchor=south west, inner sep=2pt] at (4.6,0.95) {$c_3 - \beta_3 x$};
      \node[anchor=south west, inner sep=1.5pt] at (0.06,8.02) {$Q_0$};
      \node[anchor=south west, inner sep=1.5pt] at (1.37,4.03) {$Q_1$};
      \node[anchor=south west, inner sep=1.5pt] at (3.75,1.18) {$Q_2$};
      \node[anchor=north, inner sep=2pt] at (6,-0.12) {$Q_3$};
    \end{tikzpicture}
    \caption{The optimal curve $p^*$ with $m = 3$ segments $\sigma_1, \sigma_2, \sigma_3$ between the consecutive breakpoints $Q_0, \ldots, Q_3$. Segment $\sigma_k$ lies on the threshold line $c_k - \beta_k x$ of its owner, and the winners of $W_k$ are located at $Q_k$.}
    \label{fig:envelope_a}
  \end{subfigure}
  \hfill
  \begin{subfigure}[t]{0.49\textwidth}
    \centering
    \begin{tikzpicture}[x=0.1316\linewidth, y=0.0624\linewidth, font=\footnotesize]
      \useasboundingbox (-0.9,-0.9) rectangle (6.7,9.3);
      \draw[->] (0,0) -- (6.5,0) node[right] {$x$};
      \draw[->] (0,0) -- (0,9.0) node[above] {$p$};
      \draw[gray, thin] (0,8) -- (2.667,0);
      \draw[gray, thin] (0,5.6) -- (4.667,0);
      \draw[gray, thin] (0,3) -- (6,0);
      \draw[gray, thin, dotted] (0,6.667) -- (3.333,0);
      \draw[gray, thin, dotted] (0,4.114) -- (5.143,0);
      \draw[gray, thin, dashed] (0,4.8) -- (4,0);
      \node[anchor=east] at (-0.08,8) {$c_1$};
      \node[anchor=east] at (-0.08,5.6) {$c_2$};
      \node[anchor=east] at (-0.08,4.8) {$c_2 - \eta$};
      \node[anchor=east] at (-0.08,3) {$c_3$};
      \draw[very thick] (0,8) -- (1.333,4) -- (3.714,1.143) -- (6,0) -- (6.5,0);
      \draw[very thick, dashed] (1.778,2.667) -- (2.571,1.714);
      \fill (1.333,4) circle (1.6pt);
      \fill (3.714,1.143) circle (1.6pt);
      \draw[fill=white] (1.778,2.667) circle (1.6pt);
      \draw[fill=white] (2.571,1.714) circle (1.6pt);
      \draw[-stealth, very thick, dashed, shorten >=3pt] (1.333,4) -- (1.778,2.667);
      \draw[-stealth, very thick, dashed, shorten >=3pt] (3.714,1.143) -- (2.571,1.714);
      \node[anchor=north east, inner sep=1.5pt] at (1.76,2.64) {$Q'_1$};
      \node[anchor=north east, inner sep=1.5pt] at (2.56,1.69) {$Q'_2$};
    \end{tikzpicture}
    \caption{The envelope $p_{\mathbf{c}'}$ with $c'_2 = c_2 - \eta$ and $c'_k = c_k$ for $k \neq 2$ (dashed). Lowering line $2$ by $\eta$ moves $Q_1$ down along line $1$ to $Q'_1$ and $Q_2$ up along line $3$ to $Q'_2$ (arrows).}
    \label{fig:envelope_b}
  \end{subfigure}
  \caption{Every customer of $W_1$ pays $\eta \beta_1 / (\beta_1 - \beta_2)$ less and every customer of $W_2$ pays $\eta \beta_3 / (\beta_2 - \beta_3)$ more in (b) than in (a), so the revenue collected from $\mathcal{W}$ decreases by $\eta \big( \omega_1 \beta_1 / (\beta_1 - \beta_2) - \omega_2 \beta_3 / (\beta_2 - \beta_3) \big) = \eta B_2$.}
  \label{fig:envelope_coefficients}
\end{figure}

The next lemma shows that, as long as every line of an envelope appears, the revenue collected from $\mathcal{W}$ is a linear function of the intercepts whose coefficients are the marginal revenues $B^K_k$. Thus $B^K_k$ is the decrease in this revenue when the line of $k$ is lowered by one unit.

\begin{lemma}\label{lemma:linear_revenue}
    Let $p$ be the envelope with index set $K$ and intercepts $\mathbf{c}'$. Suppose that every line of $K$ appears on $p$ and that $p \leq p^*$ pointwise. Then the breakpoint allocation of $p$ locates the winners of $W^K_k$ at the left endpoint of the line of $k^+$ for every $k \in K \cup \{0\}$. The revenue collected from $\mathcal{W}$ under $p$ equals $\sum_{k \in K} B^K_k\, c'_k$.
\end{lemma}
\begin{proof}
    As an upper envelope of lines, $p$ is convex, so its slopes flatten from left to right. Since $\beta_1 > \beta_2 > \cdots > \beta_m$ and every line of $K$ appears on $p$, the segments of $p$ with positive price lie on the lines of $K$ in increasing order of their indices, followed by the $x$-axis. Hence the breakpoints of $p$ are the point $Q'_0 \coloneqq (0, c'_{\min K})$ where the first line meets the $y$-axis and, for $k \in K$, the intersection $Q'_k$ of the lines of $k$ and $k^+$, which is the left endpoint of the line of $k^+$. The last breakpoint $Q'_{\max K}$ lies on the $x$-axis. Solving $c'_k - \beta_k x = c'_{k^+} - \beta_{k^+} x$ for $x$ gives
    \begin{equation}\label{eq:bp-height}
        y(Q'_k) = \frac{\beta_k\, c'_{k^+} - \beta_{k^+}\, c'_k}{\beta_k - \beta_{k^+}}, \qquad \text{where } c'_{m+1} \coloneqq 0.
    \end{equation}
    Since $p \leq p^*$ pointwise, every winner $j \in \mathcal{W}$ has nonnegative maximum utility under $p$, because $\max_x\{v_j(x) - p(x)\} \geq \max_x\{v_j(x) - p^*(x)\} \geq 0$, so the breakpoint allocation of $p$ allocates every $j \in \mathcal{W}$. Let $j \in W^K_k$, i.e., $\beta_{k^+} \leq \alpha_j < \beta_k$. Since the slope of $p$ changes from $-\beta_k$ to $-\beta_{k^+}$ at $Q'_k$, the breakpoint allocation locates $j$ at $Q'_k$. Hence the revenue collected from $\mathcal{W}$ under $p$ is $\sum_{k \in K \cup \{0\}} \omega^K_k\, y(Q'_k)$. By \eqref{eq:bp-height}, the intercept $c'_k$ of a line $k \in K$ enters only $y(Q'_{k^-})$ and $y(Q'_k)$, with coefficients $\beta_{k^-}/(\beta_{k^-} - \beta_k)$ and $-\beta_{k^+}/(\beta_k - \beta_{k^+})$, respectively. Collecting the terms yields $\sum_{k \in K} B^K_k\, c'_k$.
\end{proof}

\begin{lemma}\label{lemma:coefficients_nonnegative}
    $B^K_k \geq 0$ for every nonempty $K \subseteq \{1, \ldots, m\}$ and every $k \in K$.
\end{lemma}
\begin{proof}
    We first consider the full envelope and show that $B_k \geq 0$ for $k = 1, \ldots, m$. Fix $k$ and a small $\eta > 0$, and lower only segment $\sigma_k$, i.e., consider the full envelope $p_{\mathbf{c}'}$ with intercepts $\mathbf{c}' \coloneqq \mathbf{c} - \eta \mathbf{e}_k$, where $\mathbf{e}_k$ denotes the $k$-th unit vector. For $\eta$ sufficiently small, all lines still appear on $p_{\mathbf{c}'}$, and $p_{\mathbf{c}'} \leq p^*$ pointwise since $\mathbf{c}' \leq \mathbf{c}$, so Lemma~\ref{lemma:linear_revenue} applies to $p_{\mathbf{c}'}$. By Lemma~\ref{lemma:linear_revenue}, the breakpoint allocation of $p_{\mathbf{c}'}$ is an envy-free solution in which the customers in $\mathcal{W}$ pay $\sum_{l=1}^{m} B_l c'_l = \sum_{l=1}^{m} B_l c_l - \eta B_k = \mathrm{rev}(p^*) - \eta B_k$ in total, and the customers outside $\mathcal{W}$ pay nonnegative prices. By the optimality of $(p^*, X^*)$, $\mathrm{rev}(p^*) - \eta B_k \leq \mathrm{rev}(p^*)$, and hence $B_k \geq 0$.

    Every nonempty $K \subseteq \{1, \ldots, m\}$ arises from the full envelope by removing indices one at a time. It therefore suffices to show that, if all marginal revenues of an index set $K$ are nonnegative and $K' \coloneqq K \setminus \{k\} \neq \emptyset$ for some $k \in K$, then all marginal revenues of $K'$ are nonnegative. Let $a \coloneqq k^-$ and $b \coloneqq k^+$ be the neighbors of $k$ in $K \cup \{0, m+1\}$. In $K'$, $a$ and $b$ become neighbors, the groups $W^K_a$ and $W^K_k$ merge into the group $W^{K'}_a = W^K_a \cup W^K_k$ of size $\omega^K_a + \omega^K_k$, and all other groups are unchanged. By \eqref{eq:coefficients}, the marginal revenue of an index depends only on its two neighbors and the sizes of its two adjacent groups, so $B^{K'}_l = B^K_l$ for all $l \in K' \setminus \{a, b\}$. Using the identities $\beta_k(\beta_a - \beta_b) - \beta_b(\beta_a - \beta_k) = \beta_a(\beta_k - \beta_b)$ and $\beta_k(\beta_a - \beta_b) - \beta_a(\beta_k - \beta_b) = \beta_b(\beta_a - \beta_k)$, a direct computation shows that
    \begin{align*}
        B^{K'}_a
        &= \frac{\omega^K_{a^-}\, \beta_{a^-}}{\beta_{a^-} - \beta_a} - \frac{(\omega^K_a + \omega^K_k)\, \beta_b}{\beta_a - \beta_b}
        = B^K_a + \frac{\beta_k - \beta_b}{\beta_a - \beta_b}\, B^K_k, \\
        B^{K'}_b
        &= \frac{(\omega^K_a + \omega^K_k)\, \beta_a}{\beta_a - \beta_b} - \frac{\omega^K_b\, \beta_{b^+}}{\beta_b - \beta_{b^+}}
        = B^K_b + \frac{\beta_a - \beta_k}{\beta_a - \beta_b}\, B^K_k,
    \end{align*}
    where $a^-$ and $b^+$ denote the predecessor of $a$ and the successor of $b$ in $K \cup \{0, m+1\}$ and the conventions following \eqref{eq:coefficients} apply. If $a = 0$, only $B^{K'}_b$ exists and its weight $(\beta_a - \beta_k)/(\beta_a - \beta_b)$ is read as $1$, as $\beta_0 = \infty$. If $b = m+1$, only $B^{K'}_a$ exists. That is, the marginal revenue $B^K_k$ of the removed line is distributed among its two neighbors with nonnegative weights. Hence, if all marginal revenues of $K$ are nonnegative, so are all marginal revenues of $K'$.
\end{proof}

Since the lines of $L$ have intercepts of at least $\tau$, we first discard the segments of $p^*$ with small intercepts. Let $k_0$ be the smallest index with $c_{k_0} < \frac{\varepsilon V_{\max}}{2n} = (1+\delta)\tau$, and $k_0 \coloneqq m+1$ if there is none. Since the intercepts are decreasing, the segments with small intercepts are exactly $\sigma_{k_0}, \ldots, \sigma_m$. Every price of $p^*$ is at most $c_1$, so $\mathrm{rev}(p^*) \leq n c_1$, while $\mathrm{rev}(p^*) \geq \bar{v}_1 = V_{\max}$, because selling the central seat to customer~1 alone at price $\bar{v}_1$ is envy-free. Hence $c_1 \geq V_{\max}/n > \varepsilon V_{\max}/(2n)$, and therefore $k_0 \geq 2$. Let $p_0$ be the envelope with index set $K_0 \coloneqq \{1, \ldots, k_0 - 1\}$ and intercepts $(c_k)_{k \in K_0}$, i.e., $p^*$ with the suffix $\sigma_{k_0}, \ldots, \sigma_m$ discarded, and let $R_0$ denote the revenue collected from $\mathcal{W}$ under $p_0$.

\begin{lemma}\label{lemma:discard_small}
    Every line of $K_0$ appears on $p_0$, $p_0 \leq p^*$ pointwise, and $R_0 \geq \big(1 - \tfrac{\varepsilon}{2}\big)\, \mathrm{rev}(p^*)$.
\end{lemma}
\begin{proof}
    If $k_0=m+1$, then $p_0=p^*$ and the claim holds trivially, so assume $k_0\leq m$. As $p_0$ is the upper envelope of a subset of the lines of $p^*$ and the $x$-axis, $p_0 \leq p^*$ pointwise. Up to the breakpoint $Q_{k_0-1}$, the curve $p_0$ coincides with $p^*$, because the discarded lines lie below $p^*$ there. To the right of $Q_{k_0-1}$, the line of $\sigma_{k_0-1}$ is the highest of the remaining lines, so $p_0$ follows it down to the $x$-axis. In particular, every line of $K_0$ appears on $p_0$, so Lemma~\ref{lemma:linear_revenue} applies to $p_0$. The breakpoints $Q_0, \ldots, Q_{k_0-2}$ and the prices paid by $W_0, \ldots, W_{k_0-2}$ are unchanged, and the winners of $W_{k_0-1}, \ldots, W_m$ are located at the point where $\sigma_{k_0-1}$ meets the $x$-axis and pay nothing. Under $p^*$ the winners of $W_{k_0-1}, \ldots, W_m$ paid at most $y(Q_{k_0-1}) \leq c_{k_0}$ each, so
    \[
        R_0 \geq \mathrm{rev}(p^*) - n c_{k_0} > \mathrm{rev}(p^*) - \tfrac{\varepsilon}{2} V_{\max} \geq \big(1 - \tfrac{\varepsilon}{2}\big)\, \mathrm{rev}(p^*). \qedhere
    \]
\end{proof}

We now replace the remaining segments by lowered valuation lines of their owners. For every remaining segment $\sigma_k$, $k \in K_0$, we select the highest lowered valuation line of customer $j_k$ that lies on or below $\sigma_k$, i.e., $\tilde{v}_k \coloneqq v_{j_k, \ell_k}$ with $\ell_k \coloneqq \min\{\ell \geq 0 \mid \bar{v}_{j_k}/(1+\delta)^{\ell} \leq c_k\}$, which exists since $c_k > 0$. Writing $\tilde{c}_k \coloneqq \bar{v}_{j_k}/(1+\delta)^{\ell_k}$ for the intercept of $\tilde{v}_k$ and $\Delta_k \coloneqq c_k - \tilde{c}_k$ for the amount by which segment $k$ is lowered, we have $\tilde{c}_k \leq c_k$ by the choice of $\ell_k$. Moreover, if $\ell_k = 0$, then $\tilde{c}_k = \bar{v}_{j_k} \geq c_k$, and if $\ell_k \geq 1$, then $(1+\delta)\,\tilde{c}_k = \bar{v}_{j_k}/(1+\delta)^{\ell_k - 1} > c_k$ by the minimality of $\ell_k$. In both cases $\tilde{c}_k > c_k/(1+\delta)$. Hence
\begin{equation}\label{eq:lowering}
    0 \leq \Delta_k < \Big(1 - \tfrac{1}{1+\delta}\Big)\, c_k = \gamma\, c_k, \qquad \text{where } \gamma \coloneqq \tfrac{\delta}{1+\delta} = \tfrac{\varepsilon}{2},
\end{equation}
and in particular $\tilde{c}_k > c_k/(1+\delta) \geq \tau$, so that $\tilde{v}_k \in L$. The \emph{approximation curve} $\tilde{p}$ is the upper envelope of $\tilde{v}_k$, $k \in K_0$, and the $x$-axis, i.e., the envelope with index set $K_0$ and intercepts $\tilde{\mathbf{c}} \coloneqq (\tilde{c}_k)_{k \in K_0}$.

\begin{lemma}\label{lemma:approximation_curve}
    $\tilde{p} \leq p_0 \leq p^*$ pointwise, and Algorithm~1 returns a value of at least $\mathrm{rev}(\tilde{p})$.
\end{lemma}
\begin{proof}
    Since $\tilde{c}_k \leq c_k$ for all $k \in K_0$, we have $\tilde{p} \leq p_0$, and $p_0 \leq p^*$ by Lemma~\ref{lemma:discard_small}. Some of the selected lines may not appear on $\tilde{p}$. Let $\tilde{v}_{k_1}, \ldots, \tilde{v}_{k_s}$ be the lines that appear, in increasing order of $x$. Their owners $j_{k_1} < \cdots < j_{k_s}$ are strictly increasing, since the slopes of $\tilde{p}$ increase. Hence the breakpoints $\tilde{Q}_0 \coloneqq v_0 \cap \tilde{v}_{k_1} \in I_y$, $\tilde{Q}_r \coloneqq \tilde{v}_{k_r} \cap \tilde{v}_{k_{r+1}}$ for $r = 1, \ldots, s-1$, and $\tilde{Q}_s \coloneqq \tilde{v}_{k_s} \cap v_{n+1}$ lie in $I$, have strictly increasing $x$-coordinates, and satisfy $\tilde{Q}_{r-1} \in \operatorname{prec}(\tilde{Q}_r)$ for $r = 1, \ldots, s$. By Lemma~\ref{lemma:breakpoint_customers}, $D(\tilde{Q}_0)$ and $R(\tilde{Q}_r)$ are exactly the revenues collected at these breakpoints under the breakpoint allocation of $\tilde{p}$, so $D(\tilde{Q}_s) \geq D(\tilde{Q}_0) + \sum_{r=1}^{s} R(\tilde{Q}_r) = \mathrm{rev}(\tilde{p})$, and Algorithm~1 returns at least $\mathrm{rev}(\tilde{p})$.
\end{proof}

Observe that it is \emph{not} true in general that every breakpoint of $\tilde{p}$ carries a price within a factor $\frac{1}{1+\delta}$ of the corresponding breakpoint of $p^*$: lowering the flatter of two adjacent segments $\sigma_k, \sigma_{k+1}$ by $\Delta_{k+1}$ moves their intersection outward along the steeper segment and decreases its price by $\frac{\beta_k}{\beta_k - \beta_{k+1}}\Delta_{k+1}$, and $\Delta_{k+1}$ is bounded relative to the intercept $c_{k+1}$ rather than relative to the price.\footnote{In the instance of Figure~\ref{fig:example} with $\delta = 1/4$, the segment of customer~3 (intercept $6.4$) is replaced by the lowered line with intercept $7/(1+\delta) = 5.6$, and the breakpoint $(8/5, 4)$ of $p^*$ moves to $(1.694, 3.059)$. Customers 2 and 3 now pay $3.059 < 4/(1+\delta) = 3.2$. The total revenue of $\tilde p$ is nevertheless $27.86 \geq \frac{1}{1+\delta} \cdot 29.69 = 23.75$.} We therefore bound the total revenue instead of the individual prices, by a continuous deformation of $p_0$ into $\tilde{p}$, see Figure~\ref{fig:deformation}.

\begin{figure}[t]
  \centering
  \begin{subfigure}[t]{0.48\textwidth}
    \centering
    \begin{tikzpicture}[x=1.25cm, y=0.66cm, font=\footnotesize]
      \useasboundingbox (-0.7,-0.8) rectangle (5.4,8.4);
      \draw[->] (0,0) -- (5.3,0) node[right] {$x$};
      \draw[->] (0,0) -- (0,8.1) node[above] {$p$};
      \draw[gray, thin] (0,7.5) -- (2.5,0);
      \draw[gray, thin] (0,4.7) -- (3.917,0);
      \draw[gray, thin] (0,2.5) -- (5,0);
      \draw[gray, thin, dashed] (0,3.6) -- (3,0);
      \node[anchor=east] at (-0.08,7.5) {$c_1$};
      \node[anchor=east] at (-0.08,4.7) {$c_2$};
      \node[anchor=east] at (-0.08,3.6) {$\tilde{c}_2$};
      \node[anchor=east] at (-0.08,2.5) {$c_3$};
      \draw[<->, thin] (0.3,4.34) -- (0.3,3.24);
      \node[anchor=west, inner sep=1pt] at (0.35,3.55) {$\Delta_2$};
      \draw[very thick] (0,7.5) -- (1.556,2.833) -- (3.143,0.929) -- (5,0) -- (5.3,0);
      \draw[-stealth, very thick, dashed, shorten >=3pt] (1.556,2.833) -- (2,1.5);
      \draw[-stealth, very thick, dashed, shorten >=3pt] (3.143,0.929) -- (2,1.5);
      \fill (0,7.5) circle (1.6pt);
      \fill (1.556,2.833) circle (1.6pt);
      \fill (3.143,0.929) circle (1.6pt);
      \fill (5,0) circle (1.6pt);
      \draw[fill=white] (2,1.5) circle (1.6pt);
      \node[anchor=south west, inner sep=1.5pt] at (0.06,7.52) {$Q_0$};
      \node[anchor=south west, inner sep=1.5pt] at (1.6,2.86) {$Q_1$};
      \node[anchor=south west, inner sep=1.5pt] at (3.19,0.96) {$Q_2$};
      \node[anchor=north, inner sep=2pt] at (5,-0.12) {$Q_3$};
    \end{tikzpicture}
    \caption{The envelope $p_0$ (solid). Only line~2 is lowered, from $c_2$ to $\tilde{c}_2$ (dashed); $\Delta_1 = \Delta_3 = 0$. As $t$ increases, $Q_1$ moves down line~1 and $Q_2$ moves up line~3 (arrows), until they merge at the event time $t_1$ in the open circle and segment $\sigma_2$ disappears. The approximation curve $\tilde{p}$ coincides with $p_0$ outside $\sigma_2$ and follows the arrows through the open circle.}
    \label{fig:deformation_a}
  \end{subfigure}
  \hfill
  \begin{subfigure}[t]{0.48\textwidth}
    \centering
    \begin{tikzpicture}[x=4.6cm, y=0.42cm, font=\footnotesize]
      \useasboundingbox (-0.28,21.3) rectangle (1.38,35.0);
      \draw[->] (0,22.5) -- (1.1,22.5) node[right] {$t$};
      \draw[->] (0,22.5) -- (0,34.5) node[above] {$R$};
      \draw[white, line width=3pt] (0,23.0) -- (0,23.5);
      \draw (-0.015,22.85) -- (0.015,23.15);
      \draw (-0.015,23.35) -- (0.015,23.65);
      \draw (0.727,22.65) -- (0.727,22.35);
      \draw (1,22.65) -- (1,22.35);
      \node[anchor=north, inner sep=2pt] at (0,22.35) {$0$};
      \node[anchor=north, inner sep=2pt] at (0.727,22.35) {$t_1$};
      \node[anchor=north, inner sep=2pt] at (1,22.35) {$1$};
      \draw[gray, thin, dotted] (0.727,22.5) -- (0.727,30);
      \draw[gray, thin, dotted] (1,22.5) -- (1,30);
      \draw[very thick, dashed] (0,32.857) -- (1,24.643);
      \draw[very thick] (0,32.857) -- (0.727,30) -- (1,30);
      \fill (0,32.857) circle (1.6pt);
      \fill (0.727,30) circle (1.6pt);
      \fill (1,30) circle (1.6pt);
      \draw[fill=white] (1,24.643) circle (1.6pt);
      \node[anchor=east] at (-0.02,32.857) {$R_0$};
      \node[anchor=west, inner sep=2pt] at (1.03,30) {$R_1$};
      \node[anchor=west, inner sep=2pt] at (1.03,24.643) {$(1-\gamma)\, R_0$};
      \node[anchor=south, inner sep=2pt] at (0.86,30.2) {$R_t$};
      \node[anchor=north east, inner sep=2pt] at (0.7,26.5) {$(1-\gamma t)\, R_0$};
    \end{tikzpicture}
    \caption{The revenue $R_t$ collected from $\mathcal{W}$ under $p_t$. While $\sigma_2$ shrinks, $R_t$ decreases linearly with slope $-\Delta_2 B_2$; after $t_1$ it is constant, as no remaining line is lowered. It stays above the line $(1 - \gamma t)\, R_0$ (dashed), so that $R_1 \geq (1-\gamma)\, R_0$.}
    \label{fig:deformation_b}
  \end{subfigure}
  \caption{The deformation of $p_0$ into $\tilde{p}$ in the proof of Lemma~\ref{lemma:deformation}.}
  \label{fig:deformation}
\end{figure}

\begin{lemma}\label{lemma:deformation}
    $\mathrm{rev}(\tilde{p}) \geq \big(1 - \tfrac{\varepsilon}{2}\big)\, R_0$.
\end{lemma}
\begin{proof}
    We deform $p_0$ continuously into $\tilde{p}$ by lowering all remaining lines simultaneously at constant rates, and we think of the parameter $t \in [0,1]$ as time. For $t \in [0,1]$, let $c_k(t) \coloneqq c_k - t\Delta_k$ for $k \in K_0$, and let $p_t$ be the upper envelope of the lines $y = c_k(t) - \beta_k x$, $k \in K_0$, and the $x$-axis. For $t = 0$ this is the envelope $p_0$ defined above, and for $t = 1$ it is the approximation curve $\tilde{p}$. We write $K(t) \subseteq K_0$ for the set of indices of the lines appearing on $p_t$. Thus $p_t$ is the envelope with index set $K(t)$ and intercepts $(c_k(t))_{k \in K(t)}$, and $K(0) = K_0$. For every line, the set of $t$ for which it appears on $p_t$ is an interval containing $0$. Indeed, since the slopes $-\beta_k$, $k \in K_0$, and $0$ are pairwise distinct, a line appears on $p_t$ if and only if it lies strictly above all other lines and the $x$-axis at some $x \geq 0$. If this holds at $(t', x')$ and at $(t'', x'')$, then it holds at every point of the segment between these two points, because the heights $c_k(t) - \beta_k x$ of the lines are affine functions of $(t, x)$. Consequently, there are finitely many times $0 < t_1 < \cdots < t_r \leq 1$ at which lines disappear from $p_t$, the \emph{event times}, no line reappears, and $K(t)$ is constant between two consecutive of the times $0, t_1, \ldots, t_r, 1$. At every time $K(t) \neq \emptyset$, since $c_k(t) \geq \tilde{c}_k \geq \tau > 0$ for all $k \in K_0$, and $p_t \leq p_0 \leq p^*$ pointwise, since $c_k(t) \leq c_k$. Hence Lemma~\ref{lemma:linear_revenue} applies to $p_t$ for every $t \in [0,1]$. Denoting by $R_t$ the revenue collected from $\mathcal{W}$ under $p_t$, in accordance with $R_0$, and writing $B_k(t) \coloneqq B^{K(t)}_k$ for $k \in K(t)$, we obtain
    \begin{equation}\label{eq:rate}
        R_t = \sum_{k \in K(t)} c_k(t)\, B_k(t)
        \qquad \text{and} \qquad
        -\frac{d}{dt} R_t = \sum_{k \in K(t)} \Delta_k\, B_k(t),
    \end{equation}
    the former for all $t \in [0,1]$ and the latter between two consecutive event times, where $K(t)$ is constant and $R_t$ is therefore linear in $t$. By Lemma~\ref{lemma:coefficients_nonnegative}, $B_k(t) \geq 0$ for all $t$ and all $k \in K(t)$. Moreover, $R_t$ is continuous on $[0,1]$. When a line disappears at an event time $t_i$, its segment shrinks to a point, so the two breakpoints of $p_t$ adjacent to it converge to one breakpoint of $p_{t_i}$ as $t \uparrow t_i$, at which the two adjacent groups merge into one group of $K(t_i)$, while all other breakpoints and groups are unaffected. If several lines disappear at the same time, this applies to each of them.

    We now show that the function $t \mapsto R_t/(1-\gamma t)$ is nondecreasing on $[0,1]$. Note that its denominator satisfies $1 - \gamma t \geq 1 - \gamma > 1/2 > 0$ for all $t \in [0,1]$, since $\gamma = \varepsilon/2 < 1/2$. Between two consecutive event times, \eqref{eq:lowering}, $B_k(t) \geq 0$, $c_k = c_k(t) + t\Delta_k$ and \eqref{eq:rate} yield
    \[
        -\frac{d}{dt} R_t
        = \sum_{k \in K(t)} \Delta_k\, B_k(t)
        \leq \gamma \sum_{k \in K(t)} c_k\, B_k(t)
        = \gamma \sum_{k \in K(t)} \big(c_k(t) + t\Delta_k\big) B_k(t)
        = \gamma\, R_t - \gamma\, t\, \frac{d}{dt} R_t ,
    \]
    thus $-(1 - \gamma t)\frac{d}{dt}R_t \leq \gamma R_t$, i.e., $(1 - \gamma t)\frac{d}{dt}R_t + \gamma R_t \geq 0$. By the quotient rule, between two consecutive event times,
    \[
        \frac{d}{dt}\, \frac{R_t}{1 - \gamma t}
        = \frac{(1 - \gamma t)\frac{d}{dt}R_t + \gamma R_t}{(1 - \gamma t)^2}
        \geq 0 .
    \]
    As $R_t$ is continuous in $t$, the function $R_t/(1-\gamma t)$ is nondecreasing on $[0,1]$, and therefore
    \[
        R_1 \geq (1 - \gamma)\, R_0 = \big(1 - \tfrac{\varepsilon}{2}\big)\, R_0.
    \]
    Finally, $\mathrm{rev}(\tilde{p}) \geq R_1$, because by Lemma~\ref{lemma:linear_revenue} the winners of $\mathcal{W}$ are located at the breakpoints of $\tilde{p} = p_1$ and pay $R_1$ in total, and all further winners of the breakpoint allocation of $\tilde{p}$ pay nonnegative prices.
\end{proof}

\begin{thm}\label{thm:fptas}
    For every $\varepsilon \in (0, 1)$, Algorithm~1 returns a $(1-\varepsilon)$-approximate solution to the continuous concentric envy-free pricing problem in $ O(n^3 \frac{\log^3 (n/\varepsilon)}{\varepsilon^3})$ time. In other words, Algorithm~1 is an FPTAS.
\end{thm}
\begin{proof}
	We discuss the time complexity and the correctness of the algorithm separately.

	\medskip

	 \noindent \emph{Time and space complexity.} The number of intersection points in $I$ is $O(n^2 \frac{\log^2 (n/\varepsilon)}{\log^2 (1+\delta)} )$, and every point in $I$ is a potential breakpoint of the approximating pricing curve. When constructing the dynamic programming table, at every breakpoint we look up all possible preceding breakpoints situated on the steeper line determining that breakpoint. Since the total number of lines is $O(n \frac{\log (n/\varepsilon)}{\log (1+\delta)} )$, the number of preceding breakpoints is also at most $O(n \frac{\log (n/\varepsilon)}{\log (1+\delta)} )$, and computing $N(P)$ takes $O(n)$ time per point, which is dominated, as is sorting the points of $I$ by their $x$-coordinates. Therefore, the overall time complexity of the algorithm is $O(n^3 \frac{\log^3 (n/\varepsilon)}{\log^3 (1+\delta)} )$, and the space requirement is $O(|I|) = O(n^2 \frac{\log^2 (n/\varepsilon)}{\log^2 (1+\delta)} )$. Since $\log(1+\delta) = \ln\frac{1}{1-\varepsilon/2} \geq \varepsilon/2$, the running time is $O(n^3 \log^3(n/\varepsilon)/\varepsilon^3)$ arithmetic operations, which is polynomial in $n$ and $1/\varepsilon$ and does not depend on the valuations. Hence Algorithm~1 is an FPTAS.

	  \medskip

	\noindent \emph{Correctness.} By Lemma~\ref{lemma:dp_sound}, the value returned by Algorithm~1 is the revenue of an envy-free solution, which is found by tracing back the recursion, and it is at most the optimal revenue $\mathrm{rev}(p^*)$. By Lemmas~\ref{lemma:approximation_curve}, \ref{lemma:deformation} and~\ref{lemma:discard_small}, it is at least
    \(
        \mathrm{rev}(\tilde{p}) \geq \big(1 - \tfrac{\varepsilon}{2}\big)\, R_0 \geq \big(1 - \tfrac{\varepsilon}{2}\big)^2 \mathrm{rev}(p^*) \geq (1-\varepsilon)\, \mathrm{rev}(p^*).
    \)
    Hence Algorithm~1 returns a $(1-\varepsilon)$-approximate solution.
\end{proof}

\section{An algorithm for the discrete concentric envy-free pricing problem} \label{sec:disc_alg}

In this section, we present an algorithm that computes an optimal pricing for the discrete concentric envy-free pricing problem. In Section~\ref{sec:capacityDiscrete}, we derive the capacities of the seat ranges from the seat layouts introduced in Section~\ref{sec:intro}. Analogous to the continuous case, we begin by providing a technical lemma in Section~\ref{sec:characterizingDiscrete} that restricts the prices of an optimal solution to a finite grid, which is later used as the basis for the dynamic programming algorithm. The algorithm is presented and discussed in Section~\ref{sec:algorithmDiscrete}.

\subsection{Capacity}
\label{sec:capacityDiscrete}

In the discrete concentric envy-free pricing problem, the seat capacities are determined by the seat layout. Given the seat capacities, the algorithm of Section~\ref{sec:algorithmDiscrete} solves the problem in pseudo-polynomial time. Since no customer has a nonnegative valuation at distances beyond $R_{\max} \coloneqq \max_{i \in \mathcal{N}} \bar{v}_i/\alpha_i$, seats at larger distances are never sold in an envy-free solution. Throughout this section, we therefore restrict $\mathcal{S}$ to the finitely many seats within distance $R_{\max}$ of the origin. Since the seat centers form a lattice and $s_0$ lies at the origin, the capacity at a given distance coincides with a coefficient of the theta series of this lattice. See the book of Conway and Sloane for details~\cite{conway2013sphere}.

A \emph{lattice} \(\mathcal{L}\) of rank $d \leq 2$ in \(\mathbb{R}^2\) is the set of all integer linear combinations of $d$ linearly independent vectors \(\left\{\mathbf{b}_1, \ldots, \mathbf{b}_d\right\} \subset \mathbb{R}^2\), known as the basis, i.e., $\mathcal{L}=\{k_1 \mathbf{b}_1+\ldots+k_d \mathbf{b}_d \mid k_i \in \mathbb{Z} \text{ for all } 1 \leq i \leq d \}$.
The theta series of a lattice \(\mathcal{L}\) is the generating function that counts lattice points by squared length. It is defined as
\[
    \Theta_{\mathcal{L}}(q)=\sum_{\mathbf{v} \in \mathcal{L}} q^{\mathbf{v} \cdot \mathbf{v}},
\]
where \(\mathbf{v}\cdot \mathbf{v}\) is the squared Euclidean norm of \(\mathbf{v}\) and \(q\) is a formal variable. The exponents are real numbers in general. The coefficient of \( q^{r} \) in this series, denoted by \( [q^{r}] \Theta_{\mathcal{L}}(q) \), equals the number of lattice points of \( \mathcal{L} \) at squared distance \( r \) from the origin. Recall that $\text{cap}(x)$ is the number of seats at distance $x$ from the origin. If the seat centers form the lattice $\mathcal{L}$, then $\text{cap}(x) = [q^{x^2}]\,\Theta_{\mathcal{L}}(q)$.

Consider a single row of seats. For horizontal spacing \( w \), the layout is \(\Lambda_R \coloneqq \{ (w a, 0) \mid a \in \mathbb{Z} \}\), a lattice of rank one. After scaling by \(w\), this is the \(\mathbb{Z}\) lattice, with the theta series \(\Theta_{\mathbb{Z}}(q) = \sum_{a \in \mathbb{Z}} q^{a^2}\). Hence,
\[
\text{cap}(x) =
\begin{cases}
	1 & \text{if } x = 0, \\
	2 & \text{if } x = w a \text{ for some integer } a \geq 1, \\
	0 & \text{otherwise},
\end{cases}
\]
i.e., two seats at each occupied nonzero distance.

\begin{figure}
	\centering
	\begin{subfigure}[b]{0.45\textwidth}
		\centering
		\includegraphics[height=0.9\textwidth]{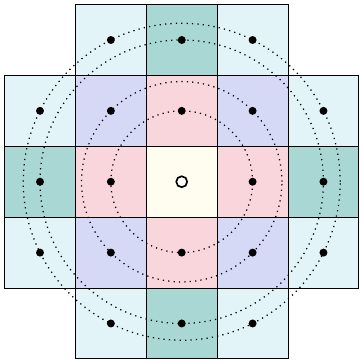}
		\caption{Illustration of the grid layout.}
		\label{fig:grid}
	\end{subfigure}
    \hfill
	\begin{subfigure}[b]{0.45\textwidth}
		\centering
		\includegraphics[height=0.9\textwidth]{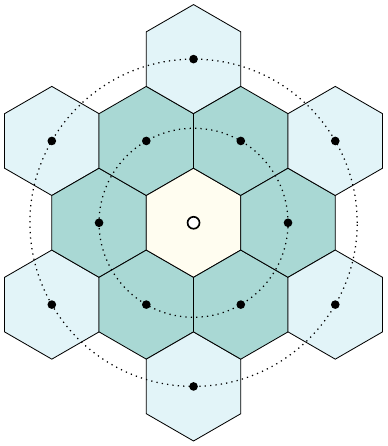}
		\caption{Illustration of the honeycomb layout.}
		\label{fig:honeycomb}
	\end{subfigure}
	\caption{Illustration of the grid and honeycomb layouts. The points are the lattice points, i.e., the seat centers. The circles indicate the seat ranges, and the tile colors indicate the range of the seat in the tile.}
	\label{fig:my_combined_figure}
\end{figure}

In the grid layout, seats are arranged in a rectangular pattern, as illustrated in Figure~\ref{fig:grid}. For horizontal spacing \(w\) and vertical spacing \(h\), the grid layout is $\Lambda_G \coloneqq \{ (w a, h b) \mid a, b \in \mathbb{Z} \}$. This forms a lattice with basis vectors \(\mathbf{b}_1 = (w, 0)\) and \(\mathbf{b}_2 = (0, h)\). The squared norm of $(wa, hb)$ is $w^2 a^2 + h^2 b^2$, so
\[
\text{cap}(x) = \big|\{(a,b) \in \mathbb{Z}^2 \mid w^2 a^2 + h^2 b^2 = x^2\}\big| = [q^{x^2}]\, \Theta_{\mathbb{Z}}(q^{w^2})\, \Theta_{\mathbb{Z}}(q^{h^2}).
\]
In the special case $w = h$, the lattice is a scaled square lattice with theta series $\Theta_{\mathbb{Z}^2, w}(q) = \sum_{(a, b) \in \mathbb{Z}^2} q^{w^2 (a^2 + b^2)}$ and $\text{cap}(x) = [q^{x^2}]\,\Theta_{\mathbb{Z}^2, w}(q)$. For $w = 1$ these coefficients are the numbers of representations of $x^2$ as a sum of two squares, with the values $1, 4, 4, 0, 4, 8, \ldots$ for $x^2 = 0, 1, 2, \ldots$.

In many venues---especially those with theater-style seating---rows are staggered for improved visibility: each row is offset by half the horizontal spacing relative to the row in front. This yields a ``honeycomb'' arrangement (Figure~\ref{fig:honeycomb}). Formally, for horizontal spacing \(w\) and vertical spacing \(h\), the honeycomb layout is $\Lambda_H \coloneqq \{(w(a+\tfrac{b}{2}),h b) \mid a,b\in\mathbb{Z}\}$. The associated lattice has basis vectors \(\mathbf{b}_1=(w,0)\) and \(\mathbf{b}_2=(w/2,\,h)\). The squared norm of a point is $w^2(a + b/2)^2 + h^2 b^2$, so
\[
\text{cap}(x) = \big|\{(a,b) \in \mathbb{Z}^2 \mid w^2 (2a+b)^2 + 4h^2 b^2 = 4x^2\}\big| .
\]
In the special case \(h = w\sqrt{3}/2\), the squared norm equals $w^2(a^2+ab+b^2)$, the lattice is a scaled hexagonal (triangular) lattice \(A_2\) with theta series $\Theta_{A_2,w}(q)=\sum_{(a,b)\in\mathbb{Z}^2} q^{\,w^2\,(a^2+ab+b^2)}$, and $\text{cap}(x)=[q^{x^2}]\Theta_{A_2,w}(q)$. For \(w=1\), the first coefficients are \(1, 6, 0, 6, 6, 0, \ldots\) for $x^2 = 0, 1, 2, \ldots$. Recall that $w$ and $h$ are center spacings and that the seats are rectangles inscribed in the tiles. For $h = w\sqrt{3}/2$, the tiles are regular hexagons of width $w$, in which a rectangle of width $w$ and depth $h$ does not fit.

In all three layouts, $\text{cap}(x)$ is computed with $O(x/\min\{w,h\} + 1)$ arithmetic operations by enumerating one coordinate and testing whether the remaining squared distance has the required form.

Recall that the optimal revenue in the uncapacitated version is unaffected by strict participation. For the capacitated case, strict participation can change the optimal revenue. Consider the following example of four customers with $(\bar v_i,\alpha_i)=(10,8),(9,7),(8,6),(7,5)$ and a single row with $w=1$, so that $\text{cap}(0)=1$ and $\text{cap}(1)=2$. Every customer values a seat at distance $1$ at $2$ and every seat at distance $2$ or more negatively. If non-winners were only required to have nonpositive utility, the prices $p(0)=10$ and $p(1)=2$ with customer~1 at the origin and two other customers at distance~$1$ would be envy-free with revenue $14$, leaving one indifferent customer unserved. Under strict participation, any price $p(1)\leq 2$ gives all four customers a nonnegative utility at a seat within distance $1$, while only three such seats exist. Hence no seat at distance $1$ is sold, and the optimal revenue is $10$. A visualization of this example is provided in Figure~\ref{fig:counterexample}.

\begin{figure}[t]
  \centering
  \begin{subfigure}[t]{0.49\textwidth}
    \centering
    \begin{tikzpicture}
      \begin{axis}[
        width=\linewidth, height=0.8\linewidth,
        axis lines=left,
        xlabel={\(x\)}, ylabel={\(p\)},
        xmin=0, xmax=2.05,
        ymin=0, ymax=11,
        xtick={0,1,2},
        ytick={0,2,4,6,8,10},
        grid=none,
        clip=false
      ]
        \draw[gray!60, thin] (axis cs:1,0) -- (axis cs:1,11);
        \draw[gray!60, thin] (axis cs:2,0) -- (axis cs:2,11);
        \addplot[thick, domain=0:1.25] {10 - 8*x};
        \addplot[thick, dashed, domain=0:9/7] {9 - 7*x};
        \addplot[thick, densely dotted, domain=0:4/3] {8 - 6*x};
        \addplot[thick, dash dot, domain=0:1.4] {7 - 5*x};
        \addplot[only marks, mark=*, mark size=2pt] coordinates {(0,10) (1,2)};
        \node[anchor=west, font=\footnotesize, align=left] at (axis cs:0.06,10.3)
          {\(p(0)=10\), \(\mathrm{cap}(0)=1\)};
        \node[anchor=west, font=\footnotesize, align=left] at (axis cs:1.06,3.6)
          {\(p(1)=2\), \(\mathrm{cap}(1)=2\)\\
           four customers have\\ utility \(0\) here, two\\ are served};
      \end{axis}
    \end{tikzpicture}
    \caption{Weak envy-freeness. Customer~1 is allocated at the origin and two of the customers 2, 3 and 4 at distance~\(1\). The remaining customer is indifferent and unserved. The revenue is \(14\).}
    \label{fig:counterexample_weak}
  \end{subfigure}
  \hfill
  \begin{subfigure}[t]{0.49\textwidth}
    \centering
    \begin{tikzpicture}
      \begin{axis}[
        width=\linewidth, height=0.8\linewidth,
        axis lines=left,
        xlabel={\(x\)}, ylabel={\(p\)},
        xmin=0, xmax=2.05,
        ymin=0, ymax=11,
        xtick={0,1,2},
        ytick={0,2,4,6,8,10},
        grid=none,
        clip=false
      ]
        \draw[gray!60, thin] (axis cs:1,0) -- (axis cs:1,11);
        \draw[gray!60, thin] (axis cs:2,0) -- (axis cs:2,11);
        \addplot[thick, domain=0:1.25] {10 - 8*x};
        \addplot[thick, dashed, domain=0:9/7] {9 - 7*x};
        \addplot[thick, densely dotted, domain=0:4/3] {8 - 6*x};
        \addplot[thick, dash dot, domain=0:1.4] {7 - 5*x};
        \addplot[only marks, mark=*, mark size=2pt] coordinates {(0,10)};
        \addplot[only marks, mark=o, mark size=2pt, fill=white] coordinates {(1,2)};
        \draw[-stealth, thick] (axis cs:1,2.35) -- (axis cs:1,4.2);
        \node[anchor=west, font=\footnotesize, align=left] at (axis cs:0.06,10.3)
          {\(p(0)=10\), \(\mathrm{cap}(0)=1\)};
        \node[anchor=west, font=\footnotesize, align=left] at (axis cs:1.06,3.6)
          {\(p(1)>2\) is forced,\\ since \(p(1)\leq 2\) would\\ require four seats\\ within distance \(1\)};
      \end{axis}
    \end{tikzpicture}
    \caption{Strict participation. Any price \(p(1)\leq 2\) gives all four customers nonnegative utility at a seat within distance~\(1\), but only three such seats exist. No seat at distance~\(1\) is sold, and the revenue is \(10\).}
    \label{fig:counterexample_strict}
  \end{subfigure}
  \caption{Consider four customers with \((\bar v_i,\alpha_i)=(10,8),(9,7),(8,6),(7,5)\) and a single row with unit spacing, so \(\mathrm{cap}(0)=1\) and \(\mathrm{cap}(1)=2\). The valuation lines \(v_1\) (solid), \(v_2\) (dashed), \(v_3\) (dotted) and \(v_4\) (dash-dotted) all pass through \((1,2)\) and are negative at distance \(2\).}
  \label{fig:counterexample}
\end{figure}

\subsection{Characterizing and encoding discrete solutions}
\label{sec:characterizingDiscrete}

In this subsection, we restrict the prices of an optimal solution to a finite grid, which allows us to encode solutions by finitely many states. Lemmas~\ref{lemma:range_pricing} to~\ref{lemma:order_preserving} do not use the absence of capacities and therefore hold verbatim in the capacitated discrete case. Hence the prices at the winners' positions are nonincreasing and convex in the distance, and the allocation is order-preserving. Lemma~\ref{lemma:piecewise_linear}, however, does not carry over. With capacities, an indifferent winner cannot be moved along her segment to its left endpoint, which need not be a seat or may be occupied, and the segment joining two consecutive occupied distances need not be parallel to any valuation line.
The algorithm below therefore works with the winners' positions and prices directly. Since strict participation is defined by strict inequalities, the existence of an optimal solution is not immediate but holds. For a fixed allocation, the prices under which every winner can afford her seat and envies no other customer form a compact set that is closed under componentwise maxima, so this set has a largest element. Raising prices only lowers the utilities of the non-winners. Hence, if any prices make the allocation feasible, then so does this largest element, which also yields the highest revenue. As there are finitely many allocations, the best of them gives an optimal solution. We now show that some optimal solution has all its prices on a finite grid.

Recall that $\mathcal{S}$ is restricted to the seats within distance $R_{\max}$ of the origin and is therefore finite. We collect all valuations at seats and all pairwise valuation gaps into
\[
\mathcal{T} \coloneqq \{ v_i(s) \mid i \in \mathcal{N},\ s \in \mathcal{S},\ v_i(s) \geq 0 \}
     \cup \{ |v_i(s) - v_i(s')| \mid i \in \mathcal{N},\ s,s' \in \mathcal{S} \}.
\]
Following the standard assumption in combinatorial optimization~\cite{korte2008combinatorial}, we assume that all values in $\mathcal{T}$ are rational, and we call such an instance \emph{rational}.
For the lattice layouts of Section~\ref{sec:capacityDiscrete}, the distances are square roots of rational numbers and hence irrational in general. We assume that all $\bar v_i$ and $\alpha_i$ are rational and round every seat distance to a nearest multiple of $1/Q$, where $Q$ is a large enough integer such that distinct distances remain distinct. This is possible since there are finitely many seat distances. Note that every range keeps its capacity. This rounded instance is rational and is solved exactly by the proposed algorithm below, whose running time grows polynomially in $Q$ for fixed remaining input.

For each \(t\in \mathcal{T} \setminus \{0\}\), write \(t=a_t/b_t\) in lowest terms with positive integers \(a_t, b_t\), and define
\[
    \mu \coloneqq \frac{\gcd\{a_t \mid t\in \mathcal{T} \setminus \{0\}\}}{\operatorname{lcm}\{b_t \mid t\in \mathcal{T} \setminus \{0\}\}}.
\]
Then \(\mu>0\), \(t/\mu \in \mathbb{Z}_+\) for all \(t\in \mathcal{T}\), and \(\mu\) is computable in polynomial time. Let \(V_{\max} = \max_{i \in \mathcal{N}} \bar{v}_i\) as before. Define the set of candidate prices
\(
\mathcal{P} \coloneqq\{k\mu \mid k=0,1,\dots, \lfloor V_{\max}/\mu \rfloor \},
\)
the set of available distances
\(
    \mathcal{D} \coloneqq \{\, \|\lambda(s)\|_2 : s\in\mathcal{S} \,\},
\)
and the grid \(G \coloneqq \mathcal{D} \times \mathcal{P}\) of candidate price--distance pairs.

\begin{lemma}\label{thm:grid_optimality}
	In the discrete concentric envy-free pricing problem with a rational instance, there exists an optimal solution $(p,X)$ such that $(x_i,p(x_i))\in G$ for every winner \(i\).
\end{lemma}
\begin{proof}
	Consider an optimal solution \((p,X)\) with set of winners $\mathcal{W}$. Raising the prices of all unoccupied distances to $V_{\max}+1$ keeps $(p, X)$ envy-free and does not change its revenue, so we may assume that every unoccupied distance is prohibitively priced. Every winner is located at a seat, so $x_i \in \mathcal{D}$ for all $i \in \mathcal{W}$, and $p(x_i) \leq v_i(x_i) \leq V_{\max}$. Let $Z' \coloneqq \{x_i \mid i \in \mathcal{W},\ p(x_i) \notin \mu\mathbb{Z}\}$ be the set of occupied distances with an off-grid price. If $Z' = \emptyset$ we are done. Otherwise, let $p'$ be the price function that equals $p + \eta$ at the distances in $Z'$ and $p$ elsewhere, for a small $\eta > 0$. We claim that $(p', X)$ is envy-free for $\eta$ sufficiently small. First, a winner $i$ with $x_i \in Z'$ has $v_i(x_i) \in \mu\mathbb{Z}$, as $v_i(x_i) \in \mathcal{T}$, and $p(x_i) \notin \mu\mathbb{Z}$, so the inequality $v_i(x_i) \geq p(x_i)$ is strict and $i$ can still afford her seat. Second, for a winner $i$ with $x_i \in Z'$ and a winner $j$ with $x_j \notin Z'$, envy-freeness gives $u_i(x_i) - u_i(x_j) = \big(v_i(x_i) - v_i(x_j)\big) - p(x_i) + p(x_j) \geq 0$. Here $v_i(x_i) - v_i(x_j) \in \mu\mathbb{Z}$ and $p(x_j) \in \mu\mathbb{Z}$, while $p(x_i) \notin \mu\mathbb{Z}$, so the difference is nonzero and hence strictly positive. Third, the utility differences between two winners located in $Z'$ are unchanged, the prices at distances in $Z'$ only increase for winners outside $Z'$ and for non-winners, and the prices elsewhere are unchanged. Hence $(p', X)$ is envy-free for $\eta$ small enough and has strictly higher revenue than $(p, X)$, a contradiction.
\end{proof}

\subsection{Algorithm}
\label{sec:algorithmDiscrete}

    We design a dynamic programming algorithm that computes an optimal solution to the discrete concentric envy-free pricing problem in pseudo-polynomial time. By Lemma~\ref{thm:grid_optimality}, we may restrict attention to solutions in which every winner is located at a distance in $\mathcal{D}$ and pays a price in $\mathcal{P}$. Let $d_1 < d_2 < \cdots < d_{|\mathcal{D}|}$ be the distances in $\mathcal{D}$. A solution is described by the sequence of occupied distances and, for each occupied distance, the price charged there and the set of winners located there. All other distances are priced prohibitively, say at $V_{\max} + 1$, so that no customer prefers them. By Lemma~\ref{lemma:order_preserving}, the winners located at an occupied distance are consecutive in the index order of the winners, and these groups appear in increasing order of their indices along increasing distances.

Consider two consecutive occupied distances $d_k < d_l$ with prices $p \geq p'$, let $i$ be the largest index of a winner at $d_k$ and let $j$ be the largest index of a winner at $d_l$, so that $i < j$. Every customer $h \in (i, j]$ is either located at $d_l$ or a non-winner, and by strict participation she is located at $d_l$ if and only if she can afford it. Hence the set of winners at $d_l$ is $W \coloneqq \{h \in (i,j] \mid v_h(d_l) \geq p'\}$, which must contain $j$ and satisfy $|W| \leq \text{cap}(d_l)$, and the customers in $(i,j] \setminus W$ are non-winners, who in addition must not be able to afford the previous point, i.e., $v_m(d_k) < p$ for all $m \in (i,j] \setminus W$. Envy-freeness between the two groups requires
\begin{equation}\label{eq:disc-slope}
    \alpha_{\min W}\,(d_l - d_k) \;\leq\; p - p' \;\leq\; \alpha_i\,(d_l - d_k),
\end{equation}
i.e., the slope of the segment joining the two price points lies between the rate of the steepest winner at $d_l$ and that of the flattest winner at $d_k$.

We now construct a dynamic programming table. Its states are the triples $S = (k, p, i)$ with $k \in \{1, \ldots, |\mathcal{D}|\}$, $p \in \mathcal{P}$ and $i \in \mathcal{N}$, representing the price point $(d_k, p) \in G$ together with customer $i$ as the last winner located there. The state value $D(S)$ is the maximum revenue collected from the customers $1, \ldots, i$ by a partial solution whose last occupied distance is $d_k$ with price $p$ and whose last winner is customer $i$, subject to the conditions above for all pairs of consecutive occupied distances up to $d_k$.

For two states $S' = (k, p, i)$ and $S = (l, p', j)$ with $k < l$ and $i < j$, let
\[
    W(S', S) \coloneqq \{h \in (i, j] \mid v_h(d_l) \geq p'\}
\]
be the set of customers located at $(d_l, p')$ if $S'$ is the state preceding $S$, and let $R(S', S) \coloneqq p' \cdot |W(S', S)|$ be the revenue collected there. The conditions of the preceding paragraph define the set of potential predecessors of $S$,
\begin{align*}
    \operatorname{prec}(S) \coloneqq \big\{ S' = (k, p, i) \;\big|\;{}& k < l,\ p \geq p',\ i < j,\ j \in W(S', S),\ |W(S', S)| \leq \text{cap}(d_l), \\
    &\text{envy-freeness condition of } \eqref{eq:disc-slope} \text{ holds, and } \\
    & v_m(d_k) < p \text{ for all } m \in (i, j] \setminus W(S', S) \big\}.
\end{align*}
The table is initialized with the possible first groups: for every state $S = (k, p, i)$, let $W_0(S) \coloneqq \{h \leq i \mid v_h(d_k) \geq p\}$ and set $D_0(S) \coloneqq p \cdot |W_0(S)|$ if $i \in W_0(S)$ and $|W_0(S)| \leq \text{cap}(d_k)$, and $D_0(S) \coloneqq -\infty$ otherwise. The states are then processed in increasing order of the distance index by the recursion
\[
    D(S) = \max\Big\{ D_0(S),\ \max_{S' \in \operatorname{prec}(S)} \big\{ D(S') + R(S', S) \big\} \Big\},
\]
where the maximum over an empty set is $-\infty$. Finally, a state $S = (k, p, i)$ is \emph{terminal} if every customer $m > i$ satisfies $v_m(d_k) < p$, and the optimal revenue is the maximum of $D(S)$ over all terminal states $S$. We refer to this dynamic program as Algorithm~2.
    \begin{thm} \label{thm:dp_correctness}
      For a rational instance, Algorithm~2 computes the optimal revenue of the discrete concentric envy-free pricing problem under strict participation in $O(n^2 |\mathcal{D}|^2 |\mathcal{P}|^2)$ time, where $|\mathcal{D}|$ is the number of distinct seat distances within $R_{\max}$ of the origin and $|\mathcal{P}| = \lfloor V_{\max}/\mu \rfloor + 1$.
    \end{thm}
    \begin{proof}
We discuss the time complexity and the correctness of the algorithm separately.

	\medskip

	\noindent \emph{Time and space complexity.} There are $O(n |\mathcal{D}| |\mathcal{P}|)$ states. For a fixed pair of price points $(d_k, p)$ and $(d_l, p')$, prefix counts of the customers who afford $(d_l, p')$ and of those who afford $(d_k, p)$ but not $(d_l, p')$, together with the index of the first customer after every index who affords $(d_l, p')$, are computed in $O(n)$ time. Afterwards, every transition $(k, p, i) \to (l, p', j)$ between these two price points is evaluated in constant time. Summing over all pairs gives $O(n^2 |\mathcal{D}|^2 |\mathcal{P}|^2)$ time, and the table requires $O(n |\mathcal{D}| |\mathcal{P}|)$ space. If all values in $\mathcal{T}$ are integers, then $\mu \geq 1$ and $|\mathcal{P}| \leq V_{\max} + 1$, so the running time is pseudo-polynomial. For rational data the same holds after multiplying all valuations by the least common denominator of the values in $\mathcal{T}$.

	\medskip

	\noindent \emph{Correctness.} We show that the value of every terminal state is the revenue of an envy-free solution (soundness), and that the optimal solution of Lemma~\ref{thm:grid_optimality} is realized by a sequence of transitions ending in a terminal state (completeness). Together, Algorithm~2 returns the optimal revenue, and an optimal solution is obtained by tracing back the recursion.

	For soundness, consider a sequence of transitions realizing the value of a terminal state, with occupied distances $d_{k_1} < \cdots < d_{k_r}$, prices $p_1 \geq \cdots \geq p_r$, winner sets $W_1, \ldots, W_r$ and last winners $i_1 < \cdots < i_r$. Price every other distance at $V_{\max}+1$ and allocate $W_a$ to $d_{k_a}$. The capacity constraints hold by construction. Let $s_a \coloneqq (p_a - p_{a+1})/(d_{k_{a+1}} - d_{k_a})$. By \eqref{eq:disc-slope}, $\alpha_{\min W_{a+1}} \leq s_a \leq \alpha_{i_a}$, so the slopes $s_a$ are nonincreasing in $a$, and we set $s_0 \coloneqq \infty$ and $s_r \coloneqq 0$. Moving from $d_{k_c}$ to $d_{k_{c+1}}$ changes the utility of a customer $h$ by $(s_c - \alpha_h)(d_{k_{c+1}} - d_{k_c})$. Hence her utility over the occupied distances is maximized at $d_{k_a}$ whenever $s_{a-1} \geq \alpha_h \geq s_a$. For a winner $h \in W_a$, this holds since $s_{a-1} \geq \alpha_{\min W_a} \geq \alpha_h \geq \alpha_{i_a} \geq s_a$, and her utility at $d_{k_a}$ is nonnegative by construction. For a non-winner $m$ with $i_a < m \leq i_{a+1}$, we have $s_{a-1} \geq \alpha_{i_a} > \alpha_m \geq \alpha_{i_{a+1}} \geq s_{a+1}$. So her utility is maximized at $d_{k_a}$ or $d_{k_{a+1}}$, where it is negative by construction. Non-winners with index below $i_1$ or above $i_r$ are handled by the initialization and the terminal condition, respectively. Thus the solution is envy-free, and its revenue equals the value of the terminal state.

	For completeness, let $(p, X)$ be the optimal solution of Lemma~\ref{thm:grid_optimality}, with occupied distances $d_{k_1} < \cdots < d_{k_r}$, prices $p_1, \ldots, p_r$ and last winners $i_1 < \cdots < i_r$, and let $S_a \coloneqq (k_a, p_a, i_a)$. The prices lie in $\mathcal{P}$ and are nonincreasing by Lemma~\ref{lemma:non_increasing}. By Lemma~\ref{lemma:order_preserving} and strict participation, a customer $h \leq i_1$ is a winner at $d_{k_1}$ if and only if $v_h(d_{k_1}) \geq p_1$, and a customer $h$ with $i_a < h \leq i_{a+1}$ is a winner at $d_{k_{a+1}}$ if and only if $v_h(d_{k_{a+1}}) \geq p_{a+1}$. Therefore, the winners at $d_{k_1}$ form $W_0(S_1)$, the winners at $d_{k_{a+1}}$ form $W(S_a, S_{a+1})$, and every non-winner has negative utility at every occupied distance. Finally, \eqref{eq:disc-slope} holds for consecutive occupied distances by the envy-freeness of the flattest winner at the nearer and of the steepest winner at the farther distance. Hence $D(S_1) \geq D_0(S_1)$, $S_a \in \operatorname{prec}(S_{a+1})$ for all $a$, and $S_r$ is terminal, so $D(S_r) \geq \mathrm{rev}(p, X)$ and Algorithm~2 returns at least $\mathrm{rev}(p, X)$.
    \end{proof}

    Algorithm~2 extends to the standard notion of weak envy-freeness, in which non-winners only need nonpositive utility with the same states and the same running time. In a transition, every customer with positive utility at one of the two consecutive price points must be located at the new point, and the remaining seats there may be filled with customers who have zero utility at it. The proof of Theorem~\ref{thm:dp_correctness} carries over, since by the soundness argument every customer maximizes her utility at one of the two adjacent occupied distances. For the instance of Figure~\ref{fig:counterexample}, the modified algorithm returns the revenue $14$.

    \section{Conclusions} \label{sec:conclusion}

    In this paper, we studied concentric envy-free pricing problems. We developed continuous and discrete variants of the problem and leveraged their inherent structures to characterize the approximate and optimal solutions. We designed a fully polynomial-time approximation scheme for the continuous setting and a dynamic programming algorithm that computes an optimal solution of the discrete setting in pseudo-polynomial time. This algorithm solves the problem under strict participation and, after a modification of its transitions, also under weak envy-freeness.

    Several questions remain open. The complexity of the continuous variant is unresolved. By Lemma~\ref{lemma:piecewise_linear}, the breakpoints of an optimal pricing curve lie on threshold lines of the winners, but, as the instance of Figure~\ref{fig:example} shows, not necessarily at intersections of valuation lines. An exact algorithm would have to identify the tight envy-freeness constraints without enumerating them. For the discrete variant, Algorithm~2 is pseudo-polynomial by Theorem~\ref{thm:dp_correctness}, and it is open whether a polynomial-time algorithm or a hardness result exists. An FPTAS for the discrete variant is a natural intermediate goal, but the rounding argument of Section~\ref{sec:cont_alg} merges groups of customers at a single breakpoint, which capacities do not permit.

    On the modeling side, three extensions appear natural.
    First, without the assumption that customers who value the central seat more are also more sensitive to distance, the orderings of the customers by $\bar v_i$ and by $\alpha_i$ no longer coincide. The proof of Lemma~\ref{lemma:order_preserving} uses only the ordering of the deterioration rates, so envy-free allocations remain order-preserving with respect to $\alpha_i$. Several of our arguments exploit the coincidence of the two orderings and would have to be reconsidered. Second, the linear decay could be replaced by a concave or convex decay, or the central seat by a stage or several focal points, which calls the convexity of optimal pricing curves into question. Third, replacing full knowledge of the valuations by distributional knowledge would bring the model closer to practice.

\section*{Declaration of generative AI and AI-assisted technologies in the manuscript preparation process}
The research presented in this paper was carried out long before generative AI tools had any noticeable impact on mathematical research, and earlier versions of the results were presented at several conferences in previous years. During the final preparation of the manuscript, the authors used Claude (Anthropic) to check the arguments for logical gaps, to improve the language and presentation and in particular to construct a missing piece in the proof of the FPTAS. After using this tool, the authors reviewed and edited the content as needed and take full responsibility for the content of the published article.

\bibliographystyle{abbrvurl}
\bibliography{lit.bib}

\end{document}